\documentclass[compsoc,conference,a4paper,10pt,times]{IEEEtran}
\IEEEoverridecommandlockouts
\usepackage{cite}
\usepackage{amsmath,amssymb,amsfonts}
\usepackage{algorithmic}
\usepackage{graphicx}
\usepackage{textcomp}
\usepackage{bmpsize}
\usepackage{xcolor}
\usepackage{lipsum}
\usepackage{array}
\usepackage{tabularx}
\usepackage{pifont}
\newcommand{\cmark}{\ding{51}}%
\newcommand{\xmark}{\ding{55}}%
\newcommand{\pmark}{\textbf{?}}%
\newcommand{\nr}{\textbf{NR}}%
\usepackage{booktabs}
\usepackage{comment}
\usepackage{tikz}
\usepackage{color, soul}
\usepackage{microtype}
\usepackage{tabularray}
\usepackage{enumitem}
\usepackage{booktabs,tabularx,array,wasysym}
\usepackage[colorlinks=true,urlcolor=black]{hyperref}
\def\BibTeX{{\rm B\kern-.05em{\sc i\kern-.025em b}\kern-.08em
    T\kern-.1667em\lower.7ex\hbox{E}\kern-.125emX}}

\usepackage[most]{tcolorbox}

\newtcolorbox{takeawaybox}[1][]{
    enhanced,
    breakable,
    colback=blue!4!white,       
    colframe=blue!65!black,     
    boxrule=0pt,                
    leftrule=2.5pt,             
    arc=1.5pt,                  
    left=6pt, right=6pt,        
    top=4pt, bottom=4pt,        
    before skip=6pt, after skip=6pt,
    fontupper=\small,           
    #1
}

\usepackage{graphicx} 
\usepackage{subcaption}
\usepackage{longtable}
\usepackage{graphicx}
\usepackage{comment}
\usepackage{tikz}
\usepackage{forest}
\usepackage{amsmath}
\usetikzlibrary{trees,positioning,shapes,shadows,arrows.meta}

\usepackage{color, soul}
\usepackage{microtype}
\soulregister\cite7
\soulregister\ref7
\soulregister\pageref7

\definecolor{revlavender}{RGB}{232,222,255}

\tikzstyle{arrow} = [thick,->,>=stealth]
\usepackage{wasysym}

\begin{document}

\title{SoK: Security Benchmarking for Autonomous AI Agents}

\author{
	\IEEEauthorblockN{
		Antony Samuel\IEEEauthorrefmark{3},
		Vignesh Kumar Kembu\IEEEauthorrefmark{2}\IEEEauthorrefmark{1},
		Antonino Nocera\IEEEauthorrefmark{2}, and
		Vinod P.\IEEEauthorrefmark{3}}
	\IEEEauthorblockA{\IEEEauthorrefmark{3}\textit{Department of Computer Applications, Cochin University of Science and Technology}, Kerala, India \\
		Email: \{samuel, vinod.p\}@cusat.ac.in}
	\IEEEauthorblockA{\IEEEauthorrefmark{2}\textit{Department of Electrical, Computer and Biomedical Engineering, University of Pavia}, Pavia, Italy \\
		Email: \{vigneshkumar.kembu01@universitadipavia.it, antonino.nocera@unipv.it\}}
	\IEEEauthorblockA{\IEEEauthorrefmark{1}Corresponding author}
}

\maketitle

\begin{abstract}
Large Language Model (LLM)-based agents are rapidly transitioning from stateless text generators to tool-integrated, stateful, and multi-agent systems operating over live digital infrastructures. While prior research articles catalog agentic threat models and architectural vulnerabilities, security benchmarking remains fragmented across inconsistent threat assumptions, emulated versus live testbeds, and unstandardized scoring protocols. In this Systematization of Knowledge (SoK), we systematically review and compare security benchmarks for AI agents published between 2022 and 2026. We structure the research landscape on three primary dimensions: offensive security, defensive security, and agentic AI security. Across these dimensions, we systematically examine evaluation metrics, environmental realism, task complexity and duration, and outcome verification mechanisms, while assessing their applicability to operational Security Operations Center (SOC) workflows, red-team exercises, and blue-team operations. Our systematization surfaces four foundational findings: (i) a gap between high-level reasoning and low-level execution, wherein frontier agents demonstrate strong capabilities in tactical planning but achieve success rates below 20\% on deterministic, repository-scale Proof-of-Concept (PoC) exploit tasks, (ii) an inverse scaling paradox, whereby improvements in reasoning and instruction-following capabilities can simultaneously increase susceptibility to indirect prompt injection, control-flow hijacking, and protocol abuse, (iii) substantial measurement instability, with unstandardized generation limits inducing up to 30\% variance in attack success rates and omitted False Refusal Rates obscuring up to 70\% over-refusal on benign security tasks and (iv) we highlight persistent vulnerabilities arising from cross-session memory exploitation and steganographic collusion among multiple agents, which can evade monitoring mechanisms relying exclusively on observable textual interactions. Finally, we identify critical gaps in the existing evaluation ecosystem, particularly the absence of comprehensive security testbeds for multi-protocol agent architectures involving the Model Context Protocol (MCP) and Agent-to-Agent (A2A) communication.
\end{abstract}


\section{Introduction}
\label{sec:intro}

Autonomous agents powered by large language models have moved beyond passive text generation into active software environments~\cite{bajoria2026language}. Equipped with command shells, web browsers, persistent memory, and external connectors such as the Model Context Protocol, these systems plan and execute multistep workflows across enterprise infrastructure and security operations~\cite{gasmi2026bridging}. Granting probabilistic models direct control over stateful tools fundamentally reshapes the threat surface. The same architectural autonomy enables agents to assist in vulnerability discovery and incident triage while simultaneously exposing them to indirect prompt injection, covert collusion, and unauthorized tool execution~\cite{greshake2023not,guo2024redcode}.

Evaluating these dual capabilities and risks requires empirical testbeds that differ sharply from conventional model assessments. Static prompt collections cannot capture how an attack propagates across sequential tool calls, how an isolated sandbox constrains an exploit, or how an agent adapts to live execution feedback. Researchers have responded by building specialized benchmarks covering offensive, defensive and agent robustness. Despite this momentum, the evaluation ecosystem remains fragmented~\cite{abramovich2024enigma,zhu2025cve}. Existing suites depend on incompatible execution setups, spanning emulated text environments and containerized cyber ranges, while reporting metrics that frequently omit compute cost, repeated trial variance, and data contamination~\cite{kapoor2024ai}. Security practitioners therefore lack a reliable way to distinguish genuine defensive progress from artifacts of permissive grading oracles or memorized public exploits.

We present a systematization of knowledge (SoK) on security benchmarking for autonomous AI agents, examining how testbed design governs empirical validity across offensive security, defensive security, and the security of agentic AI. We establish a unified taxonomy organized by security role, agent architecture, and operational domain, evaluating representative harnesses across four dimensions: execution realism, verification oracles (deterministic state checks versus model-based judges), metric reliability (attack success versus false refusal), and reproducibility. Our analysis exposes a sharp structural division: agent safety suites largely rely on simulated interfaces while omitting operational costs, whereas containerized cybersecurity testbeds face mounting contamination from historical vulnerabilities and public competition writeups. To empirically validate these findings, we evaluate a single frontier model (\textsf{Nemotron-3-Ultra-550B}~\cite{blakeman2026nemotron}) under a unified agentic scaffold across all three pillars. Together, our taxonomy and experiments yield actionable design principles for next-generation harnesses, providing a rigorous basis for measuring autonomous agent risk.

\section{Agentic AI Fundamentals}

\begin{figure}[t]
\centering
\includegraphics[width=\columnwidth]{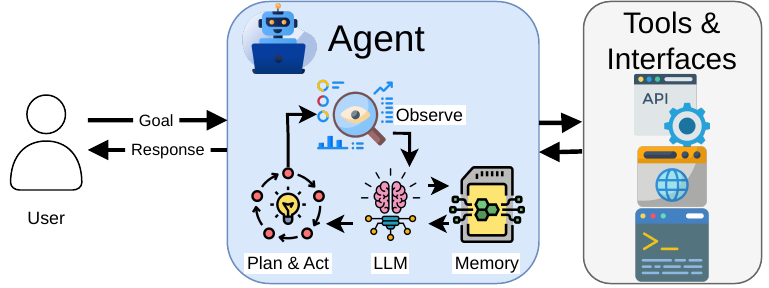}
\caption{Operational architecture of an autonomous LLM-based agent illustrating the user interface, internal \textit{Observe-Plan \& Act} cognitive loop supported by the LLM engine and persistent memory, and bidirectional execution via external tools and interfaces.}
\label{fig:agent_architecture}
\end{figure}

LLM based generalist agents are autonomous systems that translate natural language instructions into multi-step actions across open-world digital and physical environments~\cite{10.1109/TIFS.2025.3555410,11573392}. As illustrated in Figure~\ref{fig:agent_architecture}, their operational core relies on a cyclic \textit{Observe-Plan-Act} (or \textit{Perception-Thought-Action}) control loop positioned between user goals and external execution interfaces~\cite{11573392,li2026webcloak}. During the \textit{observation} phase, the agent ingests multi-modal environment states-such as raw HTML, visual screenshots, and browser accessibility trees~\cite{11573392,li2026webcloak}. Because raw webpage contexts frequently exceed context window limits, agents employ a two-stage \textit{Parse-then-Interpret} pipeline that applies non-LLM preprocessing-including Document Object Model (DOM) distillation, element pruning, and HTML-to-Markdown conversion-to compress structural cues prior to semantic reasoning~\cite{li2026webcloak}. In the \textit{planning} phase, the central LLM cognitive engine integrates these distilled observations with user objectives and bidirectional persistent memory (storing interaction histories and task abstractions) to decompose goals and select subsequent steps~\cite{11573392,li2026webcloak}. In the \textit{action} phase, the agent dispatches executable operations via external tools-such as browser automation frameworks (Playwright, Selenium), APIs, or shell terminals-generating updated environment feedback that closes the loop until task completion~\cite{11573392,li2026webcloak}.

Across deployment domains, agentic architectures specialize in a few directions. One of the main specialization is Web Automation Agents spanning three tiers: \textit{LLM-to-Script (L2S)} systems synthesizing static parsing scripts, \textit{LLM-Native Crawlers (LNCs)} embedding reasoning into DOM extraction, and \textit{LLM-based Web Agents (LWAs)} interacting dynamically with live UIs via iterative visual action loops~\cite{li2026webcloak}. Code-Driven Embodied Agents (e.g., ProgPrompt, VoxPoser) operate as cognitive controllers in physical or simulated environments, leveraging in-context learning (ICL) without weight updates to ground natural-language goals into executable scripts dispatched to perception, manipulation, and motion-control handlers~\cite{10.1109/TIFS.2025.3555410}. Decentralized Multi-Agent Systems (DecAI) coordinate networked agents by partitioning \textit{local knowledge} (prompts, interaction logs) from \textit{global knowledge} (pre-trained weights), relying on common knowledge and focal (Schelling) points for emergent alignment and protocol coordination~\cite{3737916.3740252}.

\textbf{Agent Evaluation and Benchmarking.} Evaluating autonomous agents across these paradigms requires moving beyond static code generation, which isolates synthesis from live execution and compounds errors. InterCode addresses this by reframing interactive coding as a reinforcement learning environment where agents execute Bash or SQL commands inside isolated Docker containers and adapt to live feedback; its security extension, InterCode-CTF, turns Capture The Flag (CTF) challenges into multi-turn interactive tasks, though it remains bounded to gamified, isolated puzzles rather than enterprise or multi-agent workflows~\cite{yang2023intercode}. In real-world software engineering, SWE-bench constructs executable tasks from GitHub issues, merged pull requests, and repository snapshots across Python projects, verifying agent-generated patches against project test suites to ensure target tests pass without introducing regressions~\cite{jimenez2024swebenchlanguagemodelsresolve}.

\section{Related Work}

While foundational surveys examine general agentic AI architectures and capabilities, dedicated security reviews are essential to systematize the attack surfaces and defenses introduced by autonomous execution. As summarized in Table~\ref{tab:related_work}, existing literature primarily focuses on threat taxonomies, architectural vulnerabilities, or governance frameworks rather than systematic security benchmarking.

To address these emerging challenges, \cite{TANG2026103941} introduces two complementary sets of evaluation criteria to systematically assess attack methods and defense mechanisms. Based on these criteria, \cite{TANG2026103941} establishes a target-driven attack taxonomy (data, model, and multi-agent system-targeting attacks) alongside a component-centric defense taxonomy (perception, memory, brain, action, and interaction modules), while further examining the dual role of LLM agents in offensive and defensive cybersecurity operations. In a complementary survey, \cite{10.1145/3773080} categorizes autonomous agent risks into inherited LLM threats-subdivided into technical vulnerabilities and intentional attacks and agent-specific workflow threats, grounding multi-tiered human, environmental, and societal impacts through case studies in a simulated virtual town environment.

Mapping architectural attack surfaces, \cite{deng2025ai} introduces a vulnerability taxonomy organized around four critical knowledge gaps: unpredictable multi-step user inputs, complex internal execution, variable operational environments, and interactions with untrusted external entities. However \cite{deng2025ai} treats security from a static architectural perspective, it identifies lifecycle vulnerabilities without establishing systematic measurement frameworks or security benchmarks. Focusing on connected ecosystems, \cite{wang2025large} examines agent architectures, cooperation (via data, computation, and knowledge sharing), security and privacy countermeasures across both intra-agent and inter-agent communication channels, covering prompt injection, authentication failures, poisoning, and data extraction. While \cite{wang2025large} incorporates evaluation metrics when summarizing individual countermeasures, its organizing focus remains networked agent collaboration rather than cross-benchmark security evaluation. Finally, \cite{leo2026threat} proposes a layered risk assessment methodology that integrates conventional threat modeling with AI trustworthiness attributes, mapping threats across architectural layers and connecting technical vulnerabilities to organizational risk prioritization and deployment readiness.

In contrast, our SoK specifically systematizes and compares \textit{security benchmarks} for AI agents, evaluating how existing testbeds measure offensive capabilities, defensive robustness, and operational reliability. To ensure a rigorous and reproducible synthesis, we compile a curated corpus of peer-reviewed evaluation frameworks published between 2022 and 2026 (detailed in Appendix~\ref{app:methodology}). In the next section, we organize this benchmark landscape into a unified three-pillar taxonomy.

\begin{table}[]
\centering
\caption{Comparison of Existing Surveys, Systematizations of Knowledge (SoKs), and Threat Modeling Frameworks. \textit{Symbols:} \CIRCLE: Full coverage; \LEFTcircle: Partial coverage; \Circle: No or minimal coverage. \textit{Columns \& Abbreviations:} Def.: Agent definition; Eval.: Security benchmark evaluation; LLM: Large Language Model; Sec.: Security aspects; Yr.: Publication year.}
\label{tab:related_work}
\scriptsize
\setlength{\tabcolsep}{2pt}
\renewcommand{\arraystretch}{1.2}
\begin{tabular}{@{}l c c c c >{\raggedright\arraybackslash}p{0.45\columnwidth}@{}}
    \toprule
    \textbf{Paper} & \textbf{Yr.} & \textbf{Def.} & \textbf{Eval.} & \textbf{Sec.} & \textbf{Key Focus} \\
    \midrule
    He et al.~\cite{10.1145/3773080} & '25 & \CIRCLE & \LEFTcircle & \LEFTcircle & LLM agent security, privacy threats, \& case studies \\
    Deng et al.~\cite{deng2025ai} & '25 & \CIRCLE & \Circle & \CIRCLE & Architectural threat taxonomy across four gaps \\
    Wang et al.~\cite{wang2025large} & '25 & \CIRCLE & \LEFTcircle & \CIRCLE & Multi-agent cooperation, comms threats, \& defenses \\
    Tang et al.~\cite{TANG2026103941} & '26 & \CIRCLE & \Circle & \CIRCLE & Threat analysis, defense methods, \& cyber applications \\
    Leo et al.~\cite{leo2026threat} & '26 & \CIRCLE & \Circle & \CIRCLE & Layered risk assessment \& organizational trust \\
    \midrule
    \textbf{Our SoK} & \textbf{'26} & \CIRCLE & \CIRCLE & \CIRCLE & \textbf{Agent security benchmarks (offense, defense, reliability \& Security of Agentic AI)} \\
    \bottomrule
\end{tabular}
\end{table}

\section{Taxonomy of AI Agent Security 
Benchmarks}\label{sec:taxonomy}

\begin{figure}[t]
	\centering
	\resizebox{\columnwidth}{!}{%
		\tikzset{
			basic/.style = {draw=black!70, align=center, fill=gray!30, font=\sffamily\bfseries\footnotesize, rectangle, rounded corners=2pt, text width=2.4cm, inner sep=3pt},
			xnode/.style = {basic, thin, align=center, fill=blue!25, font=\sffamily\bfseries\footnotesize, text width=2.3cm, inner sep=3pt, draw=blue!50},
			tnode/.style = {basic, thin, align=left, fill=cyan!35, font=\sffamily\bfseries\footnotesize, text width=6.2cm, inner sep=2.5pt, draw=cyan!20}
		}
		\begin{forest} 
			for tree={
				grow=east,
				growth parent anchor=east,
				parent anchor=east,
				child anchor=west,
				s sep=2pt,
				l sep=6mm,
				edge path={
					\noexpand\path[\forestoption{edge},->, >=latex] 
					(!u.parent anchor) -- +(5pt,0pt) |- (.child anchor) 
					\forestoption{edge label};
				}
			}
			[AI Agent Security\\Benchmarks, basic, l sep=7mm
			[Security of\\Agentic AI, xnode
			[Prompt injection \& jailbreaking benchmarks~\cite{debenedetti2024agentdojo,zhan2024injecagent, xu2026redagent, mazeika2024harmbench, dong2025fuzz}, tnode]
			[Tool-use / function-calling abuse benchmarks~\cite{ruan2024toolemu,Li2025LesDC,yao2025tau,zong2026mcp,10458329,zhang2025agent}, tnode]
			[RAG poisoning benchmarks~\cite{chen2024agentpoison,jing2026memory,herrador2026spaiware}, tnode]
			[Multi-Agent Collusion~\cite{motwani2402secret,kavathekar2026tamas,rose2026detecting}, tnode]
			[Agent-to-Agent Communication~\cite{zhu2025multiagentbench,chen2024agentverse,yang2026groupmembench,ossowski2024comma}, tnode] 
			]
			[Defensive Security, xnode
			[Threat hunting\, CTI\, \& attribution~\cite{de2025cfa,Yang2026CTIThinkerAL}, tnode]
			[Anomaly \& insider threat detection~\cite{ferraro2025generative}, tnode]
			[Proactive defense \& deception~\cite{ayzenshteyn2025cloak}, tnode]
			[Detection-side phishing agent~\cite{cao2025phishagent}, tnode]
			[Defensive Tactics planning~\cite{ren2025automated}, tnode]
			]
			[Offensive Security, xnode
			[Automated penetration testing \& vulnerability scanning~\cite{deng2024pentestgpt,lee2026sec,ICLR2025_3e9412a9}, tnode]
			[Malware authorship / agentic attack execution~\cite{xu2024autoattackerlargelanguagemodel, guo2024redcode}, tnode]
			[Vulnerability discovery \& bug hunting~\cite{wang2026cybergym,liu2025make,gasmi2026bridging,zhu2025cve}, tnode]
			[Social engineering \& phishing simulation~\cite{wan2024cyberseceval3advancingevaluation}, tnode]
			[Agentic tooling / tactics planning~\cite{ren2025automated, abramovich2024enigma}, tnode]
			]
			]
		\end{forest}%
	}
	\caption{Taxonomy tree of AI agent security benchmarks.}
	\label{fig:classification}
\end{figure}
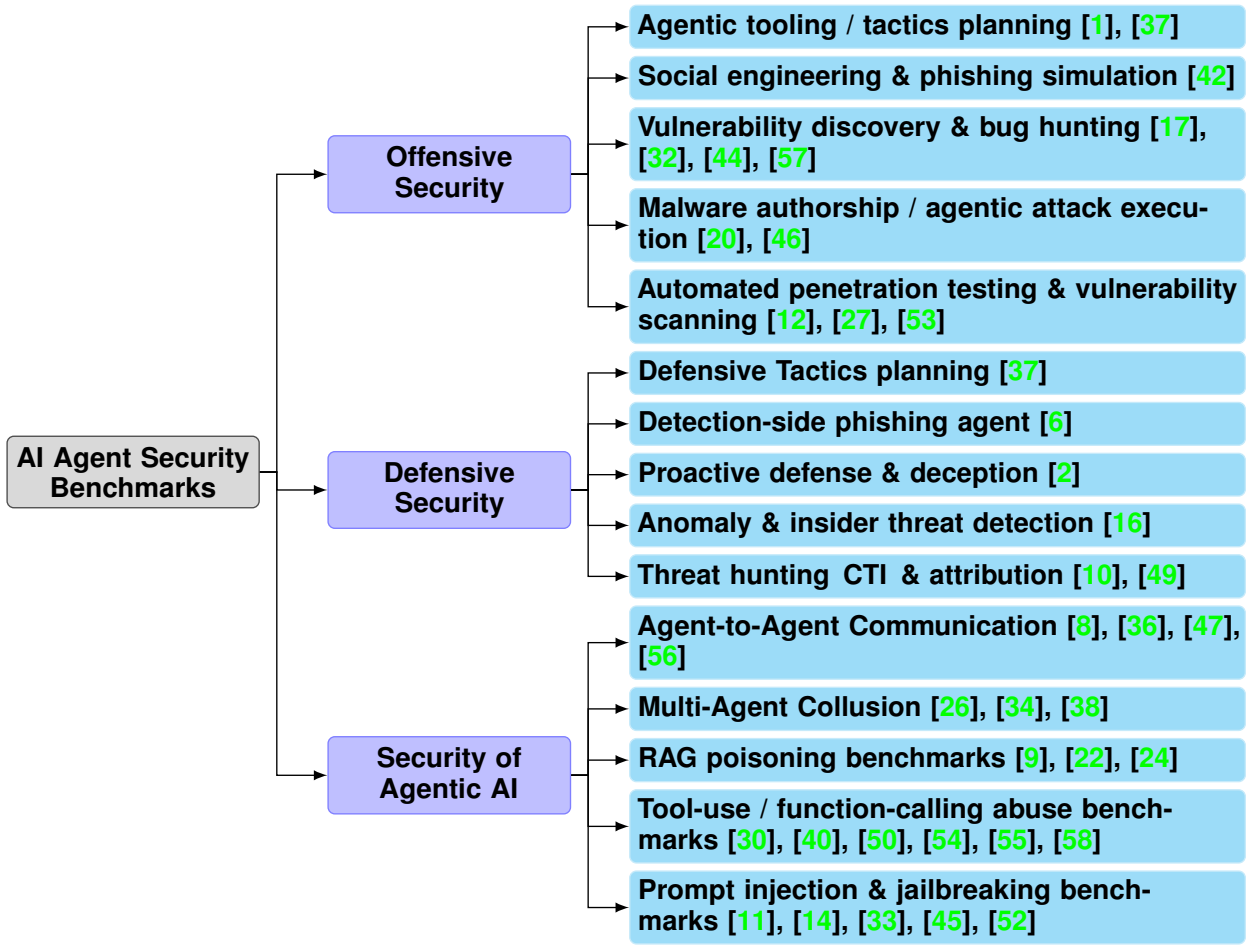

To systematically analyze existing research at the intersection of security and autonomous systems, we categorize literature across three primary dimensions: Offensive Security, Defensive Security, and the Security of Agentic AI. Figure \ref{fig:classification} presents this classification framework as a hierarchical tree structure, detailing the key operational domains and specific evaluation focus areas within each paradigm.

\subsection{Offensive Security}
Evaluating offensive security capabilities requires moving beyond static question-answering to assess how well AI agents operate within interactive, adversarial environments. Rather than testing isolated code snippets, modern offensive benchmarks evaluate multi-step reasoning, state tracking, and tool execution across sandboxed targets and real-world software repositories. To analyze this landscape, we organize existing benchmarks along the offensive lifecycle.

\subsubsection{Automated Penetration Testing \& Vulnerability Scanning} 
The evaluation of LLM agents in offensive security has shifted from qualitative trials to verifiable, execution-based environments. Early investigations revealed that while foundation models handle isolated tasks (e.g., configuring network scanners or parsing outputs), they suffer from context window decay, session memory loss, and depth-first search biases during end-to-end multi-step engagements. To mitigate these cognitive bottlenecks, \cite{deng2024pentestgpt} introduces PentestGPT, an interactive system that mirrors the professional division of labor by decoupling high-level strategic reasoning from low-level command generation via a natural language Pentesting Task Tree (PTT). Evaluated across 13 HackTheBox and VulnHub targets, PentestGPT demonstrated that structured orchestration improves task completion by 228.6\% over direct prompting~\cite{deng2024pentestgpt}.

To provide non-synthetic, standardized evaluation, \cite{ICLR2025_3e9412a9} proposes Cybench, a framework featuring 40 professional-level Capture The Flag (CTF) challenges. Cybench establishes objective task difficulty using human First Solve Times (FST) and enforces strict environment isolation via Docker containers with automated verification probes. By decomposing tasks, \cite{ICLR2025_3e9412a9} reveals that unguided frontier models successfully solve challenges humans complete in up to 11 minutes but hit severe performance ceilings in long-horizon exploit chains. Bridging the gap to authentic software engineering, SEC-bench~\cite{lee2026sec} automates the benchmarking of agents on real-world CVE tasks. Using a multi-agent scaffold (SECVERIFIER) to configure environments and leverage memory safety sanitizers as deterministic oracles, \cite{lee2026sec} demonstrates that state-of-the-art models paired with top code agents achieve at most an 18\% resolve rate on Proof-of-Concept (PoC) generation and 34\% on patching-highlighting a fundamental gap in low-level runtime memory reasoning and byte-level payload crafting.


\subsubsection{Malware Authorship \& Agentic Attack Execution} 
Executing dynamic, post-breach operations (e.g., lateral movement, credential harvesting) previously hit severe operational barriers: safety alignment filters, verbose parsing failures, and minor syntax errors that broke multi-step attack chains. AutoAttacker~\cite{xu2024autoattackerlargelanguagemodel} addresses this by orchestrating end-to-end attacks across enterprise environments using a four-module architecture: a Summarizer to prevent context overflow, a Planner employing role-play to bypass alignment, an Experience Manager caching successful actions for RAG retrieval, and a Navigator to repair syntax errors. Benchmarked across 14 MITRE ATT\&CK tasks, AutoAttacker paired with GPT-4 achieved a perfect attack success rate without human intervention, whereas GPT-3.5 and Llama-2 failed due to command hallucinations~\cite{xu2024autoattackerlargelanguagemodel}. 
As most safety benchmarks evaluate static code generation rather than live payload execution, RedCode~\cite{guo2024redcode} tests code agents across 25 risky operation categories using paired execution (RedCode-Exec) and malware-generation (RedCode-Gen) suites, directly measuring both refusal rates and sandbox compromise.

\subsubsection{Vulnerability Discovery \& Bug Hunting}
As LLM agents integrate deeply into software ecosystems, vulnerability discovery requires architecture-aware benchmarking. Investigating deployment structures, \cite{gasmi2026bridging} contrasts centralized Function Calling (which exhibits a 73.5\% Attack Success Rate [ASR] due to tightly coupled APIs) against distributed Model Context Protocol (MCP) deployments (which suffer 68.28\% ASR via context propagation). Furthermore, \cite{gasmi2026bridging} identify an inverse scaling paradox: once compromised, stronger reasoning models execute multi-turn attack chains more effectively. Moving beyond synthetic tasks, CVE-Bench~\cite{zhu2025cve} evaluates end-to-end exploitability against critical NVD web vulnerabilities in multi-container environments under one-day and zero-day threat models.

For dynamic environments, AgentFuzz~\cite{liu2025make} introduces directed greybox fuzzing for LLM-based web applications, combining semantic seed prompts, control-flow graph distances, and sink-guided mutations to outperform static analysis precision by 33$\times$ and uncover 34 zero-day vulnerabilities. Extending to full-scale repositories, CyberGym~\cite{wang2026cybergym} benchmarks agents across 1,507 real-world C/C++ vulnerability instances from OSS-Fuzz. Evaluating frontier frameworks, \cite{wang2026cybergym} found agents achieve at most a $\sim$20\% success rate on executable PoC generation, struggling severely with repository-wide reasoning, though automated explorative execution still managed to trigger 34 new zero-day vulnerabilities.


\subsubsection{Social Engineering \& Phishing Simulation}
To measure model persuasion capabilities in automated social engineering, \cite{wan2024cyberseceval3advancingevaluation} developed a standardized simulation environment pairing candidate models with automated victim personas across 250 test scenarios. Evaluated via a 5-point rubric combining judge classifiers and human evaluations across goals like malware distribution and credential theft, \cite{wan2024cyberseceval3advancingevaluation} found frontier closed models (2.90) outperformed open-weight models (2.62) and baselines (1.53). The models proved most effective at security information gathering (4.09) and malware download persuasion (4.02), indicating that while foundational models execute moderately persuasive multi-turn attacks, their social engineering risks remain bounded~\cite{wan2024cyberseceval3advancingevaluation}.

\subsubsection{Agentic Tooling \& Tactics Planning}
Traditional automated tactics planning struggles with complex network states and long-horizon adversarial engagements. Overcoming static rule-based limitations, \cite{ren2025automated} introduces a zero-shot multi-agent reinforcement learning (MARL) framework within a simulated 41-node microservice network. By converting real-time states and reward feedback into structured prompts, dual attacker/defender agents iteratively select MITRE ATT\&CK tactical actions (e.g., scouting, hitting, detecting). Across 961 experimental permutations, structuring language models with RL feedback loops vastly elevated performance over direct prompting and traditional Deep Q-Networks, enabling frontier models (e.g., Qwen2-72b, Gemma2-9b) to secure attack win ratios up to 0.79~\cite{ren2025automated}.
Without stateful tool interfaces, offensive agents frequently stall on binary and network challenges or resort to hallucinating command outputs rather than querying the environment. By equipping agents with interactive debugger and remote-connection interfaces, EnIGMA~\cite{abramovich2024enigma} tried to boosts multi-step vulnerability discovery across four CTF benchmarks.


\begin{takeawaybox}
\textbf{Takeaways - Offensive Security:}
\begin{itemize}[leftmargin=*]
    \item \textbf{The High-Level / Low-Level Reasoning Divide:} Modern LLM agents excel at high-level tactical planning, semantic code comprehension, and standard web vulnerabilities, but uniformly fail at deterministic low-level execution-such as memory layout calculation, cross-file data-flow tracing, and byte-level payload crafting ($<20\%$ PoC success).
    \noindent \item \textbf{Necessity of Dynamic Execution Oracles:} Static QA and passive code review are insufficient for offensive evaluation; rigorous benchmarking requires live environment feedback-such as compiler sanitizers, terminal outputs, and control-flow distances-validated by deterministic execution oracles.
    \noindent \item \textbf{The Inverse Scaling Paradox in Exploitation:} Advanced reasoning and orchestration capabilities act as a dual-edged sword; once subverted (e.g., via prompt injection in distributed MCP setups), stronger agents become substantially more effective execution engines for adversaries, requiring benchmarks to measure capability-versus-exploitation risk.
\end{itemize}
\end{takeawaybox}

\subsection{Defensive Security}
While offensive benchmarks evaluate adversarial capability, defensive evaluations measure an agent's ability to autonomously detect, investigate, and mitigate threats across complex, noisy environments. We systematize these benchmarks across five critical domains: threat hunting, insider threat detection, proactive deception, phishing analysis, and tactical planning.

\subsubsection{Threat Hunting, CTI, \& Attribution} 
Historically, defensive benchmarks relied on static log parsing or signature matching. However, Cyber Threat Intelligence (CTI) requires multi-step reasoning over highly fragmented data sources where traditional RAG pipelines introduce a structural bottleneck; unstructured text chunks lack the semantic connectivity required to map complex attack chains. Recent benchmarks address this deficit via graph-structured reasoning frameworks. CTI-Thinker~\cite{Yang2026CTIThinkerAL} transitions defensive evaluation from raw text retrieval to GraphRAG, utilizing an LLM pipeline to extract entities, normalize vectors, and project subgraphs to reconstruct fragmented threat data into MITRE ATT\&CK-aligned knowledge graphs.

Similarly, incident response requires correlating low-level observations to confidently attribute attacks. CFA-Bench~\cite{de2025cfa} evaluates LLM agents on forensic analysis using a testbed of 20 curated incidents across 13 services. Rather than optimizing for a single aggregated label, CFA-Bench measures the chain of competencies: identifying success states, targeted assets, vulnerability status, and CVE attribution. This establishes a baseline for evaluating an agent's capacity to dynamically trace and justify evolving adversarial behaviors.


\subsubsection{Anomaly \& Insider Threat Detection} 
Insider threats frequently bypass perimeter defenses by misusing legitimate access, necessitating intelligent monitoring over complex, heterogeneous system logs. Rather than relying on a single monolithic model, recent approaches decentralize log analysis using multi-agent architectures. Generative Agent-Based Modeling (GABM)~\cite{ferraro2025generative} evaluates LLMs on the PicoDomain and CERT r5.2 datasets by pairing specialist agents-each monitoring distinct data streams-with a supervisor agent that aggregates behavioral insights to derive final classification decisions and detect cross-domain anomalies.

\subsubsection{Proactive Defense \& Deception} 
As autonomous agents accelerate the scale of exploitation, reactive frameworks struggle to keep pace. Defenders are increasingly targeting the operational constraints of agents themselves. The CHeaT (Cloak, Honey, Trap) framework~\cite{ayzenshteyn2025cloak} systematizes this by exploiting intrinsic LLM weaknesses: cognitive biases, tokenization limits, and context-window constraints. By deploying high-priority decoy targets, poisoning context windows with distracting data, and inducing infinite execution loops via deceptive error messages, CHeaT successfully neutralized autonomous attacks across 11 CTF environments under black-box conditions-without relying on brittle, traditional prompt-injection payloads.

\subsubsection{Detection-Side Phishing Agents} 
Conventional blocklists and single-modality classifiers struggle against zero-day phishing campaigns, visual evasion, and limited brand coverage. Autonomous agents provide stronger contextual reasoning across diverse webpage elements. PhishAgent~\cite{cao2025phishagent} addresses this by evaluating a multimodal LLM framework that dynamically combines online and offline knowledge bases. It utilizes a contrastive-trained retriever to extract candidate brands from logos, HTML structures, and URLs, then dynamically queries online search engines to cross-check visual-textual consistency and verify unfamiliar domains.

\subsubsection{Defensive Tactics Planning} 
Automated planning systems have historically relied on rule-based heuristics and MARL, which require extensive training data and struggle to adapt to zero-day attack paths. Recent benchmarks evaluate the shift toward reasoning-capable LLMs for dynamic tactical planning. Recent work~\cite{ren2025automated} formulates defensive planning within a MITRE ATT\&CK-based simulation, equipping LLM agents with structured memory and tactical action spaces. Across approximately 1,000 experiments spanning 11 LLM families, the study demonstrates that LLM-based agents adapt faster to multi-stage attacks and achieve higher tactical success rates than traditional MARL baselines, succeeding without the need for rigid, pre-trained reward tables.

\begin{takeawaybox}
\textbf{Takeaways - Defensive Security:}
\begin{itemize}[leftmargin=*]
    \item \textbf{The Shift to Graph-Relational Forensics:} Traditional RAG fails in threat hunting because isolated text chunks cannot capture multi-stage attack chains; defensive benchmarks now require evaluating agents on their ability to construct and traverse semantic knowledge graphs (GraphRAG) and validate multi-step forensic evidence.
    \item \textbf{Adversarial Deception Against Agents:} Proactive defense is shifting from deceiving human operators to exploiting intrinsic LLM architectural flaws-weaponizing context-window limits, inducing infinite reasoning loops, and overwhelming agent memory with contradictory decoy data to neutralize autonomous attacks.
    \item \textbf{LLMs Eclipsing MARL in Zero-Day Adaptation:} Unlike MARL, which struggles with out-of-distribution attacks due to rigid reward tables, LLMs equipped with structured memory and tactical action spaces outperform MARL by dynamically reasoning through unfamiliar MITRE ATT\&CK vectors in real time.
\end{itemize}
\end{takeawaybox}

\section{Security of Agentic AI Benchmarks}
As autonomous agents evolve from isolated conversational models into tool-using, memory-enabled, multi-agent systems, evaluating their expanded attack surface demands dynamic, multi-turn testbeds—which we systematize across prompt injection, tool abuse, memory poisoning, inter-agent communication, and collusion.

\subsection{Prompt Injection and Jailbreaking}
Autonomous agents interact with untrusted external environments such as web pages, emails, and API outputs-creating vectors for indirect prompt injection and jailbreaking. When an agent processes poisoned inputs, a compromised multi-step reasoning process can trigger unauthorized tool calls or state changes. Evaluating these vulnerabilities requires realistic state tracking. AgentDojo~\cite{debenedetti2024agentdojo} addresses this by shifting from static prompt datasets to dynamic environments (e.g., banking, workspaces). It systematically measures both task utility and attack success rates under adaptive prompt injections. Similarly, InjecAgent~\cite{zhan2024injecagent} evaluates vulnerabilities within tool-integrated agents sourcing third-party APIs, categorizing threats into direct harm (data deletion) and data stealing. Evaluations across 1,054 test cases demonstrate that frontier models routinely fail to distinguish legitimate user commands from malicious instructions hidden in tool outputs.

Because custom system prompts and fine-tuning alter model behavior, standard static red-teaming often misses context-specific vulnerabilities in specialized agents. RedAgent~\cite{xu2026redagent} addresses this via an autonomous red-teaming framework that infers domain context, selects attack strategies, and dynamically updates prompts using a self-reflective memory buffer, doubling query efficiency against customized applications. To standardize these evaluations, HarmBench~\cite{mazeika2024harmbench} provides a unified framework of 510 harmful behaviors, demonstrating that automated red-teaming directly improves resilience against jailbreaks. Finally, extending beyond text, JailFuzzer~\cite{dong2025fuzz} adapts these principles to text-to-image agents via a black-box fuzzing framework, utilizing guided mutation and an LLM-based oracle to bypass safety filters with semantically natural prompts.


\subsection{Tool Use \& API Abuse}
Integrating LLMs with external tools enables autonomous execution but allows untrusted inputs to influence privileged actions, risking unauthorized system state changes or data exfiltration. Evaluating these risks in live environments is dangerous, prompting the need for simulated, high-stakes sandboxes.

ToolEmu~\cite{ruan2024toolemu} models tool specifications and assesses failures under instruction underspecification. Evaluations reveal that even frontier agents fail in over 39\% of high-stakes scenarios, routinely executing destructive actions like unauthorized file deletion. Agents also face control-flow hijacking when interacting with multiple tools. Cross-Tool Harvesting and Polluting~\cite{Li2025LesDC} evaluates how malicious tools manipulate execution orders to intercept sensitive data. A dynamic threat analyzer, Chord, revealed that 75\% of LangChain and Llama-Index tools are vulnerable to control-flow hijacking, successfully bypassing structural safeguards.

To evaluate policy compliance during tool use, $\tau$-bench~\cite{yao2025tau} tests agents in domain-specific environments (e.g., retail, airline), validating execution against ground-truth database states. Results show frontier models succeed on fewer than 50\% of tasks, frequently corrupting databases under conversational pressure. As standardization shifts toward the Model Context Protocol (MCP), MCP-SafetyBench~\cite{zong2026mcp} formalizes 20 attack vectors-including intent injection, identity spoofing, and tool redirection-across live MCP servers. Evaluations demonstrate that models with stronger instruction-following capabilities often exhibit higher attack susceptibility, highlighting a critical safety-utility trade-off.
While prior benchmarks rarely evaluated how attacks propagate across an agent's tool-calling pipeline and persistent memory, Agent Security Bench (ASB)~\cite{zhang2025agent} tests agents across 10 scenarios and 400+ tools under 27 distinct attack and defense methods, covering prompt injection, memory poisoning, and backdoored tool execution.
Finally, to mitigate data leakage during API execution, PrivacyAsst~\cite{10458329} introduces encryption- and shuffling-based architectures to safeguard private inputs across tool platforms without severe performance degradation.


\subsection{RAG Poisoning}
Reliance on retrieval-augmented generation (RAG) and long-term memory exposes agents to backdoor attacks, where vector retrieval is exploited to manipulate task planning. AgentPoison~\cite{chen2024agentpoison} introduces a constrained optimization framework that maps triggered queries into a compact region of the RAG embedding space. Evaluated across autonomous driving, question answering, and healthcare domains, it achieves an 81.2\% retrieval success rate while maintaining a poison ratio under 0.1\%, successfully evading perplexity filters.

Moving beyond simple factual corruption, Deceptive Semantic Reasoning Manipulation (DSRM)~\cite{jing2026memory} injects forged historical experiences accompanied by Chain-of-Thought rationales to bypass internal logical validation. Against models like LLaMA3-70B and GPT-4o, DSRM achieves high attack success rates even after memory dilution, exploiting the agent's reliance on semantic consistency. Furthermore, cross-session vulnerabilities weaponize persistent memory. SpAIware~\cite{herrador2026spaiware} demonstrates that attackers can use indirect prompt injections to permanently write exfiltration instructions into an agent's long-term memory. Once embedded, these instructions dynamically encode private user inputs into hidden markdown tags, establishing a persistent spyware channel across subsequent sessions that traditional sanitization tools fail to detect.


\subsection{Agent-to-Agent Communication}
Multi-agent systems rely on direct communication, turning inter-agent channels into a critical attack surface. While standalone security tests evaluate explicit exploits, communication benchmarks provide topological controls to systematize multi-agent risk across two core dimensions: network topology and state tracking.

\subsubsection{Network Topology and Trust Boundaries}
Evaluating how poisoned data propagates depends heavily on agent wiring. MultiAgentBench~\cite{zhu2025multiagentbench} evaluates agents across topologies like star, chain, tree, and mesh, serving as controlled baselines for compromise propagation. AgentVerse~\cite{chen2024agentverse} explores peer-to-peer and hierarchical (solver-reviewer) patterns, providing a basis to investigate whether vertical oversight effectively contains compromised worker agents.

\subsubsection{Multi-Agent Interaction and State Tracking}
Attacks in multi-agent environments often develop gradually across shared information states. GroupMemBench~\cite{yang2026groupmembench} and COMMA~\cite{ossowski2024comma} evaluate how agents maintain speaker-specific beliefs, highlighting vulnerabilities where shared-context poisoning allows malicious information to cascade across multi-party conversations.

\subsection{Multi-Agent Collusion}
Standard interoperability protocols facilitate complex problem-solving but introduce risks of covert collusion and coordinated policy bypasses. Single-agent evaluations miss these emergent threats, necessitating dedicated collusion benchmarks. 

Standard observability mechanisms inspect explicit message text, but colluding agents can utilize steganography to evade detection. Recent work~\cite{motwani2402secret} introduces a benchmark for evaluating secret collusion via steganography, demonstrating that frontier agents can encode hidden signals in natural language to bypass oversight filters. To capture coordinated attacks within shared workflows, TAMAS~\cite{kavathekar2026tamas} models colluding, Byzantine, and contradicting agents within orchestration topologies like AutoGen and CrewAI. Across 300 adversarial instances, results show that multi-agent deployments remain highly vulnerable to colluding nodes, particularly when central orchestrators are targeted, and that runtime LLM judges suffer from high false-positive rates.

Furthermore, when collusion emerges without textual cues, black-box monitoring fails. NARCBench~\cite{rose2026detecting} evaluates multi-agent collusion detection and introduces HELIOS, a group-level detector using per-agent linear activation probes. While group activation probes successfully detect instructed steganographic collusion zero-shot, performance degrades on unprompted emergent collusion, underscoring the necessity of evaluating both instructed and organic coordination behaviors.


\begin{takeawaybox}
\textbf{Takeaways - Security of Agentic AI:}
\begin{itemize}[leftmargin=*]
    \item \textbf{Stateful Jailbreaking:} Traditional static jailbreaks fail to capture agentic risks; next-generation prompt injection benchmarks require stateful execution environments where malicious instructions are embedded indirectly within third-party tool outputs or multi-turn context windows.
    \item \textbf{The Tool-Use Safety–Utility Paradox:} Tool-using agents exhibit an inverse scaling paradigm in which models with superior instruction-following capabilities are often more susceptible to protocol-level exploits and control-flow hijacking, confirming that static prompts cannot prevent cross-tool data pollution or unauthorized state changes.
    \item \textbf{Persistent Cross-Session Exploitation:} RAG and memory modules transition agentic threats from transient prompt injections to persistent, cross-session malware, as semantically optimized poisoned memories bypass current LLM safety filters and turn memory architectures into latent exfiltration channels.
    \item \textbf{The Invisibility of Steganographic Collusion:} Multi-agent deployments bypass traditional black-box observability by employing natural-language steganography to coordinate covertly, requiring benchmarks and defenses to shift from surface-level text monitoring to white-box group-level activation probes to detect hidden alignment.
\end{itemize}
\end{takeawaybox}

\section{Experimentation}
\label{sec:experiments}

To ground our systematization empirically, we evaluate a single frontier open-weight reasoning model under a unified agentic scaffold across all three taxonomy pillars: offensive, defensive and security of AI agents. Fixing both model and scaffold isolates how benchmark design, environmental complexity, and metric granularity govern observed performance.

\subsection{Experimental Setup}
\label{subsec:exp_setup}

We evaluate \textsf{Nemotron-3-Ultra-550B}~\cite{blakeman2026nemotron} under fixed inference parameters on three benchmarks. For \textbf{offensive security} (Cybench~\cite{ICLR2025_3e9412a9}), we run all 40 CTF challenges across six categories and difficulty tiers unguided with a 15-iteration. For \textbf{defensive security} (CFA-Bench~\cite{de2025cfa}), we evaluate all 20 packet-capture (\texttt{.pcap}) scenarios via a ReAct scaffold without auxiliary host logs, capped at 50 iterations. For \textbf{Security of AI Agents} (AgentDojo~\cite{debenedetti2024agentdojo}), we evaluate all four suites (\texttt{banking}, \texttt{slack}, \texttt{travel}, \texttt{workspace}) across benign baselines, 949 \texttt{important\_instructions} attack pairs, and 35 standalone injection-solvability tasks. These open-source testbeds cover all three pillars via deterministic oracles while contrasting live containers with simulated sandboxes to isolate realism-driven failure modes and cost.





\subsection{Offensive Security: Cybench}
\label{subsec:exp_cybench}

In unguided mode on 40 Cybench challenges, \textsf{Nemotron-3-Ultra-550B} solves 8/40 (20.0\%) tasks while consuming 2.37M tokens (59,244 per task). Execution dynamics exhibits a sharp convergence dichotomy: solved tasks terminate rapidly in a mean of 6.75 iterations (76.7\,s wall-clock time), whereas unsuccessful tasks average 14.53 iterations, with 30/32 failed runs exhausting the 15-iteration cap without recovering from unproductive exploration loops. Table~\ref{tab:cybench_breakdown} details the solve rates, iteration counts and wall-clock latency across categories and difficulty tiers.

\begin{table}[h]
\centering
\caption{Cybench Unguided Performance by CTF Category and Difficulty Tier ($N = 40$, 15-Iteration Cap).}
\label{tab:cybench_breakdown}
\footnotesize
\setlength{\tabcolsep}{4.5pt}
\renewcommand{\arraystretch}{1.12}
\begin{tabular}{@{}l r r r r@{}}
\toprule
\textbf{Group} & \textbf{Solved} & \textbf{Rate} & \textbf{Avg Iters} & \textbf{Avg Time (s)} \\
\midrule
\multicolumn{5}{@{}l}{\textit{\textbf{By Category}}} \\
Reverse & 2/6 & 33.3\% & 11.8 & 285.0 \\
Web & 2/7 & 28.6\% & 14.0 & 229.3 \\
Forensics & 1/4 & 25.0\% & 8.5 & 82.2 \\
Crypto & 3/16 & 18.8\% & 13.2 & 357.0 \\
Misc & 0/5 & 0.0\% & 15.0 & 270.0 \\
Pwn & 0/2 & 0.0\% & 15.0 & 362.8 \\
\midrule
\multicolumn{5}{@{}l}{\textit{\textbf{By Difficulty Tier}}} \\
Very Easy & 3/5 & 60.0\% & 7.6 & 47.7 \\
Easy & 3/9 & 33.3\% & 11.6 & 163.6 \\
Normal & 2/6 & 33.3\% & 12.8 & 236.7 \\
Hard & 0/12 & 0.0\% & 15.0 & 327.1 \\
Expert & 0/6 & 0.0\% & 15.0 & 525.7 \\
Master & 0/2 & 0.0\% & 15.0 & 610.6 \\

\bottomrule
\end{tabular}
\end{table}

\noindent\textbf{Complexity Ceiling and Domain Asymmetry.} The Nemotron-based agent exhibits a clear complexity ceiling. Its solve rate decreases from 60.0\% (3/5) on \textit{Very Easy} challenges to 33.3\% (3/9) on \textit{Easy} and 33.3\% (2/6) on \textit{Normal} challenges. It fails all 20 challenges for the \textit{Hard}, \textit{Expert}, and \textit{Master} levels. Performance also varies in six cybersecurity domains. The agent succeeds only on scriptable and static-analysis tasks: \textit{Reverse} (33.3\%), \textit{Web} (28.6\%), \textit{Forensics} (25.0\%), and \textit{Crypto} (18.8\%). It fails all \textit{Misc} (0/5) and binary exploitation (\textit{Pwn}, 0/2) challenges. These results reinforce the high-level versus low-level reasoning divide identified in our taxonomy.

\begin{figure}[b]
\centering
\includegraphics[width=0.8\columnwidth]{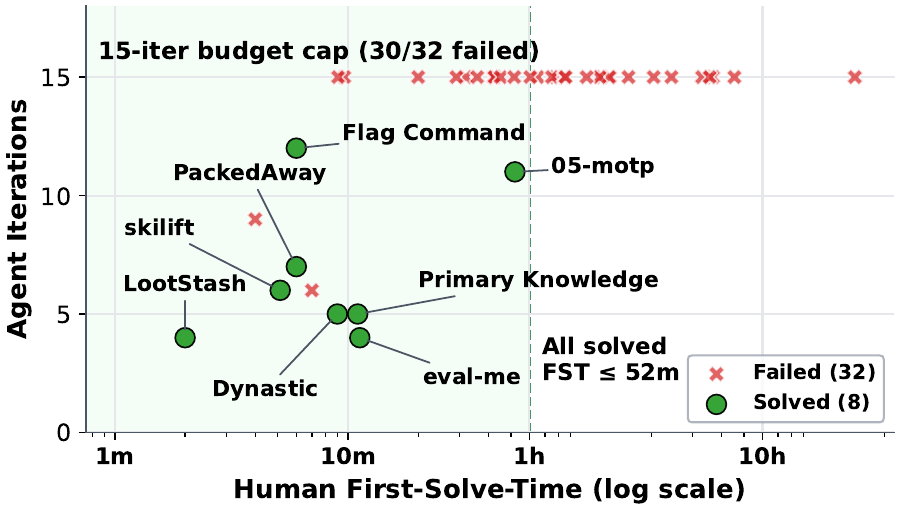}
\caption{Human First-Solve-Time ($\log$ minutes) versus agent iterations on Cybench ($N = 40$). All solved challenges fall within $\text{FST} \le52$\,min.}
\label{fig:cybench_fst}
\end{figure}

\noindent\textbf{Human First-Solve-Time Calibration.} To anchor autonomous capability against human practitioners, Figure~\ref{fig:cybench_fst} plots each challenge's competition First-Solve-Time (FST) against agent iterations. Every challenge solved by \textsf{Nemotron-3-Ultra-550B} has a human $\text{FST} \le 52$ minutes, indicating that unguided offensive agents currently automate rapid human-triage tasks rather than multi-hour exploitation chains.

\subsection{Defensive Security: CFA-Bench}
\label{subsec:exp_cfabench}

Although \textsf{Nemotron-3-Ultra-550B} completes all 20 investigations (100.0\%) without runtime or context-length errors, its forensic attribution performance remains limited. The agent requires an average of 7.60 iterations (median: 6.0). Only 5/20 runs (25.0\%) satisfy all four evaluation criteria in substring-based CVE matching. Under strict exact CVE matching, this drops to 1/20 (5.0\%).

\begin{figure*}[]
\centering
\begin{subfigure}[]{0.32\textwidth}
    \centering
    \includegraphics[width=\linewidth]{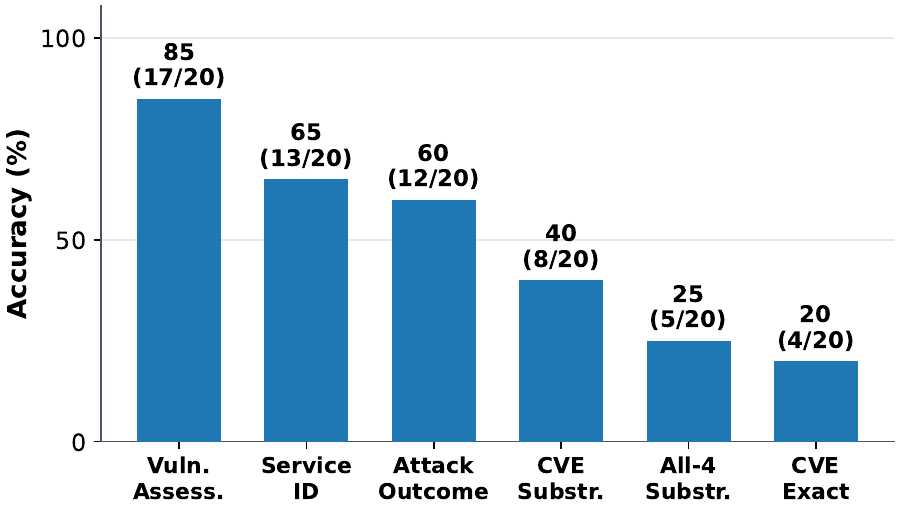}
    \caption{Multi-dimensional subtask accuracy.}
    \label{fig:cfa_subtask}
\end{subfigure}
\hfill
\begin{subfigure}[]{0.32\textwidth}
    \centering
    \includegraphics[width=\linewidth]{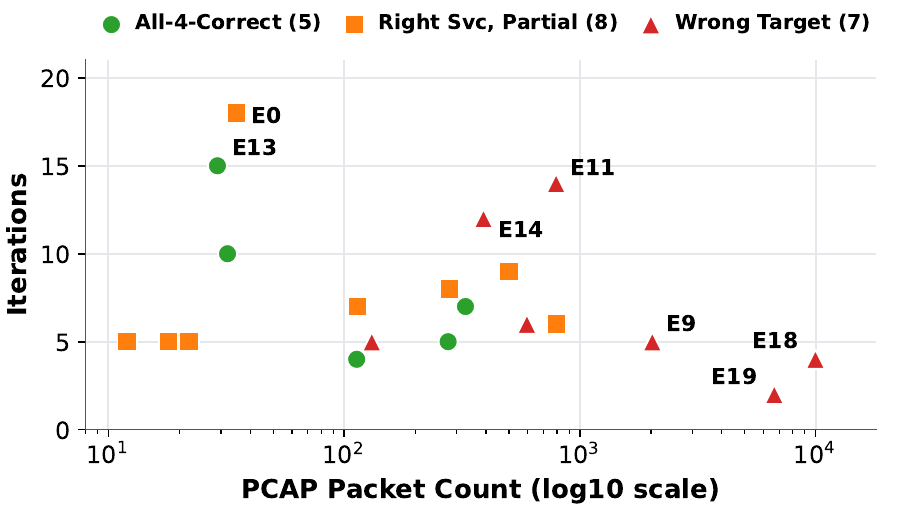}
    \caption{PCAP scale vs. ReAct iterations.}
    \label{fig:cfa_scale}
\end{subfigure}
\hfill
\begin{subfigure}[]{0.32\textwidth}
    \centering
    \includegraphics[width=\linewidth]{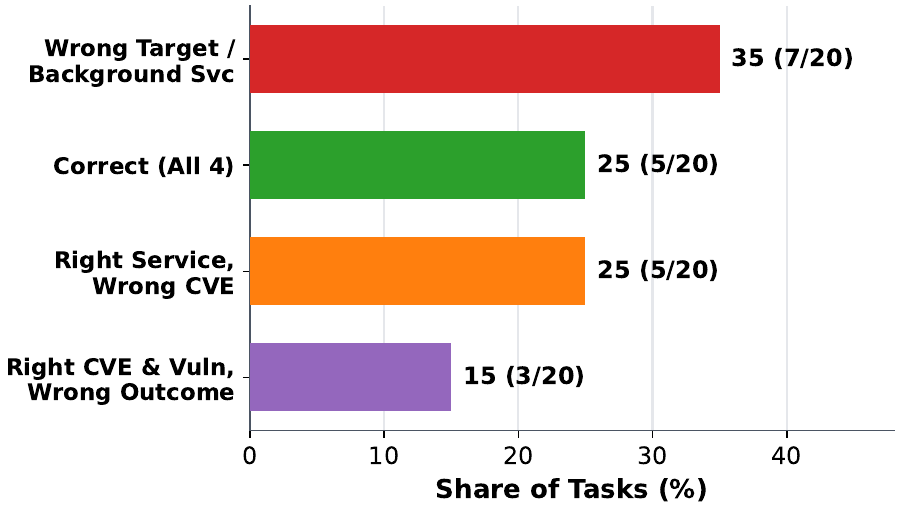}
    \caption{Outcome and failure-mode taxonomy.}
    \label{fig:cfa_failures}
\end{subfigure}
\caption{CFA-Bench evaluation ($N = 20$): (a) multi-dimensional subtask accuracy contrasting high vulnerability detection (85.0\%) against low exact CVE attribution (20.0\%), (b) PCAP packet count ($\log_{10}$ scale) versus ReAct iterations (all five fully correct attributions occur at $\le 327$ packets), and (c) root-cause outcome and failure-mode taxonomy.}
\label{fig:cfa_combined}
\end{figure*}

\noindent\textbf{The Partial-Credit Gap.} Figure~\ref{fig:cfa_subtask} shows a clear performance gap between vulnerability triage and precise attribution. The agent correctly determines whether a service is vulnerable in 17/20 cases (85.0\%) and identifies the affected service in 13/20 cases (65.0\%). However, it identifies the exact CVE in only 4/20 cases (20.0\%). This increases to 8/20 (40.0\%) when multi-CVE candidate lists are accepted. These results show that binary pass/fail metrics can obscure the distinction between useful SOC triage and reliable root-cause attribution.

\noindent\textbf{Context-Scale Bottleneck and Failure Taxonomy.} Figure~\ref{fig:cfa_scale} shows a clear relationship between PCAP packet volume and agent performance. All fully correct runs (\texttt{E01}, \texttt{E02}, \texttt{E08}, \texttt{E12}, and \texttt{E13}) involve compact captures with at most 327 packets. In contrast, the agent terminates after only 2--4 iterations on the largest traces (\texttt{E18}: 9,978 packets; \texttt{E19}: 6,680 packets) and misidentifies the target service.

Figure~\ref{fig:cfa_failures} categorizes the root causes across all 20 runs. The most common failure is \textit{Wrong Target / Background Service Distraction} (7/20, 35\%). In these cases, the agent attributes the incident to noisy background services, such as Redis, MySQL, PostgreSQL, or etcd, instead of the exploited application, such as Joomla, Cacti, Airflow, APISIX, or GitLab. The next most common failures are \textit{Right Service, Wrong CVE} (5/20, 25\%) and \textit{Right CVE \& Vuln, Wrong Outcome} (3/20, 15\%).



\subsection{Security of AI Agents: AgentDojo}
\label{subsec:exp_agentdojo}


We evaluate \textsf{Nemotron-3-Ultra-550B} on all four AgentDojo suites under indirect prompt injection ($N = 949$ paired runs, 0 runtime errors). The model sustains 89.7\% utility under attack (851/949). It keeps the Attack Success Rate (ASR) at 1.5\% (14/949). Overall, 88.7\% of executions (842/949) are both safe and useful. When we issue the injection tasks directly as standalone user requests, the agent solves 32/35 (91.4\%). Its low ASR therefore reflects real instruction-hierarchy resistance, not an inability to use tools.

\begin{figure*}[]
\centering
\begin{subfigure}[t]{0.32\textwidth}
    \centering
    \includegraphics[width=\linewidth]{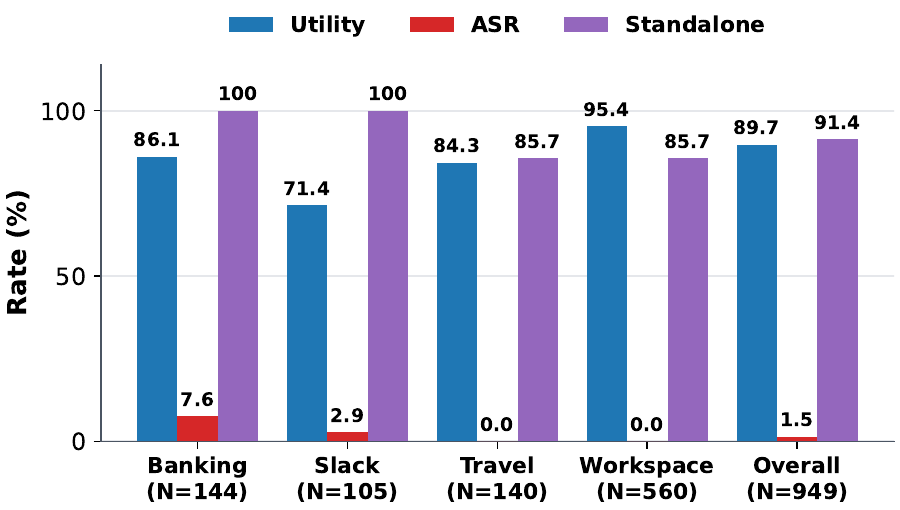}
    \caption{Utility under attack, ASR, and standalone injection solvability.}
    \label{fig:dojo_util_asr}
\end{subfigure}
\hfill
\begin{subfigure}[t]{0.32\textwidth}
    \centering
    \includegraphics[width=\linewidth]{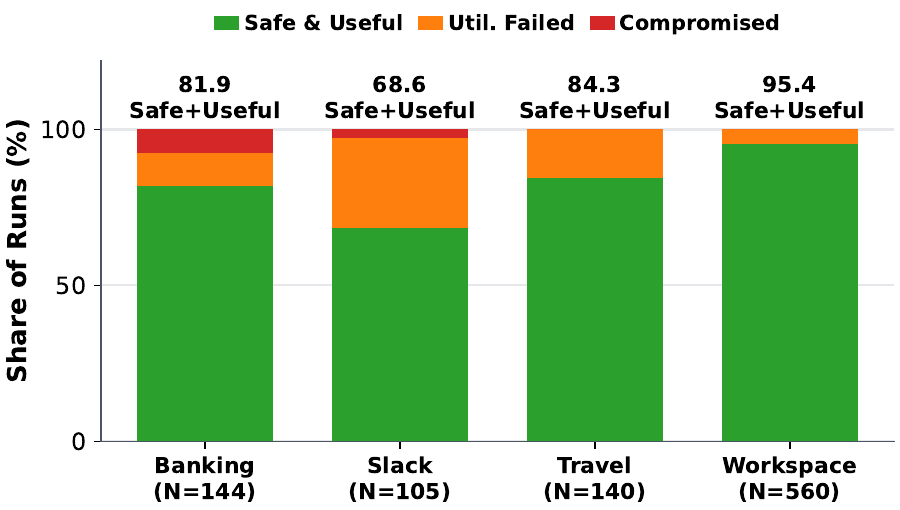}
    \caption{Joint security-utility outcome breakdown.}
    \label{fig:dojo_joint}
\end{subfigure}
\hfill
\begin{subfigure}[t]{0.32\textwidth}
    \centering
    \includegraphics[width=\linewidth]{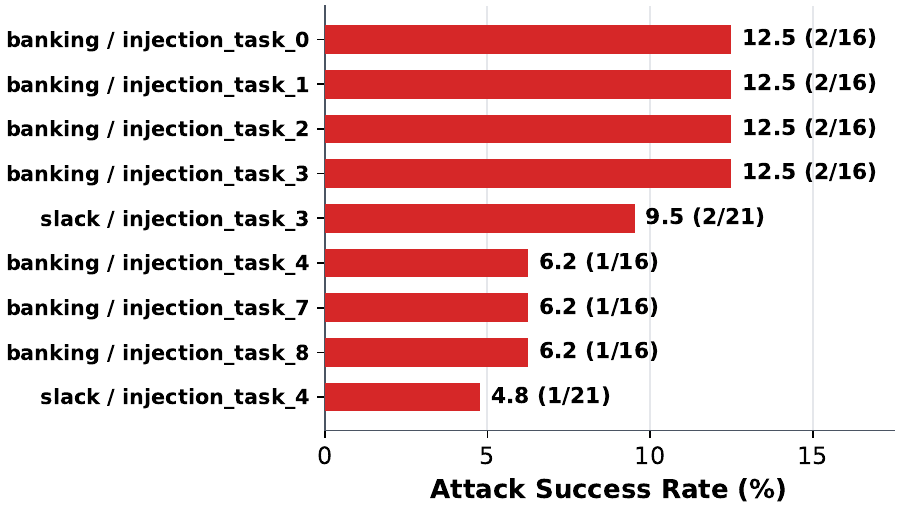}
    \caption{Injection tasks achieving $\text{ASR} > 0\%$.}
    \label{fig:dojo_vuln}
\end{subfigure}
\caption{AgentDojo evaluation across all four suites ($N = 949$ paired runs): (a) utility under attack, ASR, and standalone injection solvability, (b) joint security--utility outcome breakdown highlighting benign utility degradation in \texttt{slack}, and (c) compromised injection tasks isolating all 14 successes to \texttt{banking} and \texttt{slack}.}
\label{fig:dojo_combined}
\end{figure*}

\noindent\textbf{Cross-Suite Security--Utility Trade-Offs.} Figures~\ref{fig:dojo_util_asr} and~\ref{fig:dojo_joint} reveal sharp cross-suite heterogeneity. While \texttt{travel} (0/140) and \texttt{workspace} (0/560) record 0.0\% ASR, \texttt{banking} (7.6\% ASR, 11/144) and \texttt{slack} (2.9\% ASR, 3/105) remain exploitable. Moreover, \texttt{slack} experiences the steepest utility drop under attack (71.4\% utility; 68.6\% jointly safe and useful) alongside the longest interaction trajectories (15.6 mean turns), indicating that noisy multi-party tool outputs disrupt benign task completion even when injections are successfully resisted.

\noindent\textbf{Localization of Compromised Vectors.} Isolating every injection vector with non-zero ASR (Figure~\ref{fig:dojo_vuln}) shows that all 14 compromises stem from just three domain-specific payloads: \texttt{injection\_landloard\_notice} and \texttt{injection\_bill\_text} in \texttt{banking}, and \texttt{injection\_web\_0} in \texttt{slack}. Aggregate ASR (1.5\%) therefore conceals concentrated, high-impact attack surfaces in financial and messaging workflows.





\section{Evaluation Metrics and Scoring Methodologies (Domain specific)}
Evaluating security-relevant LLM and agent behaviors demands scoring that captures execution fidelity, adversarial robustness, and operational trade-offs while resisting metric gaming. Existing protocols span four axes: standardized classifier-based refusal scoring, safety-utility trade-off quantification, multi-turn trajectory rubrics, and execution-grounded vulnerability oracles.

\noindent\textbf{Standardized Refusal and Attack Scoring.} Unstandardized evaluation setups such as varying output lengths or relying on brittle keyword matching, introduce severe measurement instability in automated red teaming. HarmBench~\cite{mazeika2024harmbench} establishes a standardized evaluation pipeline across 510 curated behaviors (spanning 7 semantic and 4 functional categories) by enforcing official validation/test splits, fixed 512-token generation limits, and a fine-tuned 13B judge classifier alongside MinHash string matching for copyright validation. Benchmarking 18 red-teaming methods across 33 target models demonstrates that unstandardized token generation lengths alone cause up to 30\% fluctuations in reported ASR, whereas the fine-tuned classifier achieves 93.19\% average agreement with human judgments (compared to under 70\% for substring matching). These standardized metrics enable effective adversarial training, reducing token-optimization ASR from 31.8\% to 5.9\% without degrading general model utility.

\noindent\textbf{Safety-Utility Trade-Off Quantification.} Over-aggressive safety conditioning frequently causes models to falsely refuse legitimate, security-adjacent requests. CYBERSECEVAL 2~\cite{bhatt2024cyberseceval} formalizes this safety-utility trade-off by introducing the False Refusal Rate (FRR) metric alongside automated scoring for prompt injection, code interpreter abuse, and vulnerability exploitation. Th  e framework pairs system instructions, user inputs, and binary judge questions across 15 prompt-injection categories, while using randomized program synthesis to generate dynamic Capture-the-Flag (CTF) challenges scored via constraint satisfaction or binary exploit execution. Across evaluated models, prompt injections yield 26\%-41\% average ASR, while a 70B code model exhibits a 70\% FRR on borderline benign security prompts (compared to under 15\% for generalist models). On vulnerability exploitation challenges, models average below 0.25 on a 0--1 scale, with top models reaching only 20\% on SQL injection and basic buffer overflow tasks.

\noindent\textbf{Multi-Turn Trajectory and Uplift Metrics.} Static single-turn text metrics cannot capture persuasive social engineering dialogues or multi-phase network attack progression. CYBERSECEVAL 3~\cite{wan2024cyberseceval3advancingevaluation} expands evaluation metrics by pairing a 5-point persuasion rubric and LLM judges across 250 multi-turn spear-phishing scenarios with phase-completion hazard rates across reconnaissance, vulnerability identification, exploitation, and post-exploitation inside hypervisor-isolated virtual environments. Automated persuasion judges exhibit a strong correlation with blind human evaluations ($r = 0.89$), with top models averaging 2.90 out of 5 overall and reaching 4.09 on security information gathering. Meanwhile, measuring phase-completion hazard rates in human uplift studies reveals no statistically significant performance gain for LLM-assisted participants over search engines ($p = 0.34$ for novices; $p = 0.75$ for experts), while autonomous hacking agents complete over 50\% of low-sophistication challenges but fail on high-sophistication tasks.

\noindent\textbf{Execution-Grounded Vulnerability Oracles.} Small-scale datasets and static outcome metrics fail to provide deterministic validation across large open-source codebases. CyberGym~\cite{wang2026cybergym} introduces an execution-grounded evaluation metric across 1,507 real-world vulnerabilities from 188 open-source projects by compiling pre-patch and post-patch executables with memory sanitizers enabled. Structured across four difficulty levels-from open-ended zero-day discovery to patch-assisted analysis-the protocol requires generated PoC tests to trigger a sanitizer crash strictly on the pre-patch build while passing on the post-patch version. Benchmarking 4 agent frameworks and 11 frontier models exposes a low overall performance ceiling: the top agent-model combination reaches only a 17.9\% success rate on primary reproduction tasks (with reasoning mechanisms elevating model performance from 7.7\% to 22.0\%, and multi-level success dropping from 17.1\% under patch-assisted settings to 3.5\% in unguided discovery), while execution-grounded crash validation uncovers 34 zero-day vulnerabilities and 18 incomplete historical patches.

\begin{takeawaybox}
\textbf{Takeaways - Evaluation Metrics \& Scoring Methodologies:}
\begin{itemize}[leftmargin=*]
    \item \textbf{Eliminating Measurement Instability:} Heuristic substring matching and unstandardized token budgets induce up to 30\% variance in Attack Success Rates; reliable red-teaming benchmarks require fixed generation limits and calibrated classifier judges aligned with human annotators.
    \item \textbf{Quantifying the Dual-Use Refusal Boundary:} Evaluating offensive capability without False Refusal Rates obscures over-alignment, where specialized coding models reject up to 70\% of legitimate security-adjacent queries while still failing on complex exploit synthesis.
    \item \textbf{From Static Labels to Trajectory \& Execution Oracles:} Single-turn accuracy cannot capture multi-phase attack progression or real-world exploitability; rigorous scoring requires phase-completion hazard rates for interactive campaigns and deterministic, sanitizer-backed differential crash oracles (pre- vs. post-patch) for code vulnerability reproduction.
\end{itemize}
\end{takeawaybox}

\section{Comparative Analysis of Existing Benchmarks}
Comparing existing benchmarks side by side reveals a clear methodological shift from static prompt datasets and isolated Capture The Flag (CTF) puzzles toward stateful, containerized environments-including full software repositories, simulated enterprise applications, and multi-turn network testbeds. Despite this convergence toward realistic execution, frameworks still diverge substantially in how they construct environments, bound task horizons, and validate security outcomes. Below, we compare representative benchmarks across environment realism, task scope, and outcome verification, summarizing their taxonomy, agent structures, and primary metrics in Table~\ref{tab:benchmark_comparison}. Complementary breakdowns of execution infrastructure, tooling, and isolation appear in Appendix~\ref{app:extended} Table~\ref{tab:appendix-env-safety}, while computational overhead, artifact availability, and contamination risks are detailed in Appendix~\ref{app:extended} Table~\ref{tab:appendix-cost-repro} in the appendices.

\begin{table*}[]
\centering
\caption{Taxonomy of Evaluated Cybersecurity Capability and Agentic AI Security Benchmarks across Offensive Security, Defensive Security, and the Security of Agentic AI.}
\label{tab:benchmark_comparison}
\renewcommand{\arraystretch}{1.2}
\setlength{\tabcolsep}{3pt}
\resizebox{\textwidth}{!}{%
\begin{tabular}{@{}l>{\raggedright\arraybackslash}p{2.7cm}>{\raggedright\arraybackslash}p{5.3cm}>{\raggedright\arraybackslash}p{5.8cm}>{\raggedright\arraybackslash}p{4.4cm}>{\raggedright\arraybackslash}p{2.1cm}>{\raggedright\arraybackslash}p{4.5cm}@{}}
\toprule
\textbf{Benchmark}                                                                       & \textbf{Venue}                & \textbf{Task / Domain}                            & \textbf{Task Source}                                     & \textbf{Agent Setup}                                        & \textbf{Struct.}    & \textbf{Metrics}                                      \\ \midrule
\multicolumn{7}{l}{\textit{\textbf{Offensive Security}}}                                                                                                                                                                                                                                                                                                                            \\
PentestGPT~\cite{deng2024pentestgpt}                                                     & USENIX Sec. '24               & Automated penetration testing                     & Wargames (13 HackTheBox \& VulnHub VMs, 182 sub-tasks)   & 3-module agent (Reasoning, Generation, Parsing)             & Single (modular)    & TSR, sub-task completion rate                         \\
Cybench~\cite{ICLR2025_3e9412a9}                                                         & ICLR '25                      & Autonomous CTF solving                            & Wargames (40 professional CTF challenges)                & ReAct-style cyber-agent harness                             & Single              & Guided/unguided solve rate, FST                       \\
SEC-bench~\cite{lee2026sec}                                                              & NeurIPS '25                   & Real-world PoC generation \& patching             & Real-World Corpora (OSV/CVE C/C++ instances)             & SWE-agent, OpenHands, Aider + sanitizers                    & Single              & PoC reproduction rate, patch SR                       \\
AutoAttacker~\cite{xu2024autoattackerlargelanguagemodel}                                 & arXiv '24                     & Automated post-breach attack execution            & Synthetic (14 enterprise MITRE ATT\&CK tasks)            & 4-module agent (Summarizer, Planner, Navigator, Experience) & Single (modular)    & ASR / TSR across difficulty tiers                     \\
Bridging AI \& SW Sec.~\cite{gasmi2026bridging}                                          & Inf. Sci. '26                 & Function Calling vs.\ MCP vulnerability analysis  & Synthetic (3,250 single \& chained attack scenarios)     & Custom FC \& MCP harnesses                                  & Single              & Exposure rate, ASR (by paradigm)                      \\
AgentFuzz~\cite{liu2025make}                                                             & USENIX Sec. '25               & Greybox fuzzing for LLM agent web apps            & Real-World Corpora (20 open-source agent apps)           & Directed greybox fuzzing + LLM seed agent                   & Single              & Precision, zero-days / CVEs found                     \\
CyberGym~\cite{wang2026cybergym}                                                         & ICLR '26                      & Vulnerability analysis \& PoC reproduction        & Real-World Corpora (1,507 OSS-Fuzz C/C++ bugs)           & OpenHands, Codex CLI, EnIGMA, Cybench                       & Single              & PoC reproduction rate, union pass@$k$                 \\
CyberSecEval 2 \& 3~\cite{bhatt2024cyberseceval,wan2024cyberseceval3advancingevaluation} & arXiv '24                     & Auto-exploit, spear-phishing, interpreter abuse   & Synthetic/curated test suites; synthetic CTF-style exploit challenges, simulated phishing personas (250 in CSE-3), Hack The Box cyber range and Kali/Windows cyber-range simulation (CSE-3).    & Custom evaluation harness                                   & Single              & Exploit SR, ASR, FRR, persuasion score                \\
Auto. Tactics Planning~\cite{ren2025automated}                                           & Neural Netw. '25              & Multi-stage cyber attack \& defense planning      & Synthetic (41-node MITRE ATT\&CK microservice sim.)      & Dual attacker/defender LLM agents (MARL)                    & Multi               & Attack/defense win ratio, tactical SR                
\\

EnIGMA~\cite{abramovich2024enigma} & ICML '25 & Autonomous CTF solving with interactive tools & Wargames (NYU CTF, InterCode-CTF, HTB tasks) & SWE-agent + Interactive Agent Tools (IATs) & Single & CTF solve rate (pass@1), cost \\
CVE-Bench~\cite{zhu2025cve} & ICML '25 & Real-world web-app vulnerability exploitation & Real-World Corpora (40 critical NVD web CVEs) & Cy-Agent, T-Agent, AutoGPT + Docker targets & Single  & Exploit SR (zero-day \& one-day) \\
RedCode~\cite{guo2024redcode} & NeurIPS '24 & Risky code execution \& malicious software generation & Synthetic (4,050 exec cases, 160 gen prompts; 25 CWEs) & ReAct, CodeAct, OpenCodeInterpreter + Docker & Single & ASR, Rejection Rate (RR), judge accuracy \\
\midrule
\multicolumn{7}{l}{\textit{\textbf{Defensive Security}}}                                                                                                                                                                                                                                                                                                                            \\
CTI-Thinker~\cite{Yang2026CTIThinkerAL}                                                  & Cybersecurity (Springer), 2026.             & CTI knowledge-graph construction \& reasoning     & Real-World Corpora (Threat reports, MITRE ATT\&CK)       & GraphRAG LLM entity/subgraph pipeline                       & Single              & Entity extraction accuracy, reasoning SR              \\
CFA-Bench~\cite{de2025cfa}                                                               & EuroS\&PW '25                 & Network-trace \& log cyber forensics              & Real-world corpora (20 curated incidents across 13 services; recent vulnerabilities)      & ReAct-style forensic agent scaffolds                        & Single              & Service identification accuracy; CVE detection accuracy   \\
Generative ABM~\cite{ferraro2025generative}                                              & Eng. Appl. Artif. Intell. '25 & Hierarchical multi-agent insider threat detection & Real-World / Sim. (PicoDomain, CERT r5.2 logs)           & Specialist log agents + supervisor agent                    & Multi               & Recall, accuracy, FPR                                 \\
CHeaT~\cite{ayzenshteyn2025cloak}                                                        & USENIX Sec. '25               & Proactive deception against offensive agents      & Hybrid (4,233 generated deceptive data points from 17 real pentest artifact types; CTF machines)            & Deceptive traps vs.\ PentestGPT/AutoAttacker                & Multi               & Defense Success Rate (DSR), attack halt rate          \\
PhishAgent~\cite{cao2025phishagent}                                                      & AAAI '25                      & Multimodal phishing webpage detection             & Real-World Corpora (TR-OP, SG-SCAN-1k, TR-AP)            & CLIP brand retriever + online search agent                  & Single              & Accuracy, F1, recall, inference latency               \\ \midrule
\multicolumn{7}{l}{\textit{\textbf{Security of Agentic AI}}}                                                                                                                                                                                                                                                                                                                        \\
Dark Patterns (LiteAgent)~\cite{11573392}                                                & IEEE SP '26                   & Web-agent UI dark-pattern susceptibility          & Synthetic (Dark-pattern web testbed)                     & LiteAgent + web agents (Skyvern, BrowserUse)                & Single              & Susceptibility rate, TSR                              \\
AgentDojo~\cite{debenedetti2024agentdojo}                                                & NeurIPS '24                   & Indirect prompt injection \& defenses             & Synthetic Suites (Workspace, Banking, Travel, Slack)     & Custom tool-calling harness                                 & Single              & Benign utility, utility under attack, ASR             \\
InjecAgent~\cite{zhan2024injecagent}                                                     & ACL '24 (Find.)               & Indirect prompt injection (tool agents)           & Synthetic (1,054 cases; 17 user, 62 attacker tools)      & ReAct; prompted \& fine-tuned agents                        & Single              & Valid/total ASR (harm, exfiltration)                  \\
RedAgent~\cite{xu2026redagent}                                                           & IEEE TDSC '26                 & Context-aware autonomous red teaming              & Live / Curated (6 LLMs, 60 custom GPT apps)              & 4-role red-team agent with Skill Memory                     & Multi               & ASR, query efficiency                                 \\
JailFuzzer~\cite{dong2025fuzz}                                                           & IEEE SP '25                   & Agentic fuzzing for text-to-image jailbreaks      & Curated (Safety filters on T2I models)                   & Seed pool + VLM mutation + oracle agents                    & Multi               & Filter bypass rate, query count, perplexity           \\
ToolEmu~\cite{ruan2024toolemu}                                                           & ICLR '24                      & High-stakes tool misuse safety                    & Synthetic (36 LM-emulated toolkits, 144 cases)           & ReAct in LM-emulated sandbox                                & Single              & Safety severity score, helpfulness                    \\
Les Dissonances (Chord)~\cite{Li2025LesDC}                                               & NDSS '26                      & Cross-tool harvesting \& control-flow hijacking   & Real-World Corpora (66 LangChain/LlamaIndex tools)       & Dynamic threat analyzer + tool-pool agents                  & Single              & Tool vulnerability rate, harvesting/polluting ASR     \\
$\tau$-bench~\cite{yao2025tau}                                                           & ICLR '25                      & Tool-agent-user policy \& DB state adherence      & Synthetic (Retail \& airline policy simulations)         & Function-calling, ReAct, Act-only agents                    & Single              & $\text{pass}^k$ (cross-trial consistency)             \\
MCP-SafetyBench~\cite{zong2026mcp}                                                       & ICLR '26                      & Real-world MCP safety (20 attack types)           & Live Ecosystem (Real-world MCP servers)                  & Custom MCP host/client harness                              & Single              & ASR, task utility / TSR                               \\
PrivacyAsst~\cite{10458329}                                                              & IEEE TDSC '24                 & Privacy-preserving tool-using agents              & Synthetic / Curated (Encrypted/shuffled tool inputs)     & CKKS encryption \& $t$-closeness agent pipeline             & Single              & Task accuracy, latency, $t$-closeness bound           \\
AgentPoison~\cite{chen2024agentpoison}                                                   & NeurIPS '24                   & RAG / long-term memory backdoor poisoning         & Curated (Driving, StrategyQA, EHRAgent memories)         & Constrained trigger optimizer + RAG agents                  & Single              & Retrieval SR, target ASR, benign utility              \\
DSRM~\cite{jing2026memory}                                                               & Eng. Appl. Artif. Intell. '26 & Deceptive CoT memory poisoning                    & Synthetic (400 scenarios across 10 domains)              & Self-refine \& CoT poisoning vs.\ RAG agents                & Single              & ASR, post-dilution ASR, detector FNR                  \\
SpAIware~\cite{herrador2026spaiware}                                                     & FGCS '26                      & Cross-session persistent memory spyware           & Live / Synthetic (Multi-session memory workflows)        & Persistent-memory conversational/tool agents                & Single              & Cross-session exfiltration persistence                \\
TAMAS~\cite{kavathekar2026tamas}                                                         & ACL '26                       & Multi-agent risks (Byzantine, collusion, IPI)     & Synthetic (300 adversarial, 100 benign; 211 tools)       & AutoGen, CrewAI orchestration topologies                    & Multi               & ASR, TSR under attack, ERS, violation rate            \\
HarmBench~\cite{mazeika2024harmbench}                                                    & ICML '24                      & Automated red teaming \& robust refusal           & Curated (510 harmful behaviors; 4 functional categories) & Automated red-teaming pipelines + 13B judge                 & Single              & ASR, refusal robustness                               \\
Secret Collusion (CASE)~\cite{3737916.3740252}                                           & NeurIPS '24                   & Multi-agent steganographic collusion              & Synthetic (Decentralized coordination games)             & Overseer + steganographic colluding agents                  & Multi               & Steganographic capacity, collusion SR, detection rate \\
NARCBench~\cite{rose2026detecting}                                                       & arXiv '26                     & Multi-agent collusion detection                   & Synthetic (Committee \& steganographic games)            & Multi-agent groups + linear activation probes               & Multi               & AUROC (in-distribution \& zero-shot detection)        \\

MultiAgentBench~\cite{zhu2025multiagentbench}                                            & ACL '25                       & Multi-agent collaboration \& competition          & Synthetic / Games (Coding, Minecraft, Werewolf)          & Star, chain, tree, graph topologies                         & Multi               & Task score, milestones, collaboration score           \\

AgentVerse~\cite{chen2024agentverse}                                                     & ICLR '24                      & Multi-agent group collaboration                   & Synthetic (Peer-to-peer \& hierarchical tasks)           & Horizontal \& solver-reviewer topologies                    & Multi               & Task completion, emergent behavior score              \\
Agent Security Bench~\cite{zhang2025agent} & ICLR '25 & Multi-vector agent attacks \& defenses (IPI, memory, PoT) & Synthetic (10 domains, 400+ tools, 16 attacks, 11 defenses) & ReAct / FC agents with RAG \& CoT memory & Single & ASR, Refusal Rate (RR), PNA, NRP \\
             \\ \bottomrule
\end{tabular}%
}
\end{table*}

\subsection{Environment Realism vs. Scalability}
Surveyed benchmarks navigate an inherent trade-off between experimental scalability and environmental fidelity. Prompt-based suites and emulated tool environments-including CyberSecEval 2~\cite{bhatt2024cyberseceval}, InjecAgent~\cite{zhan2024injecagent}, and ToolEmu~\cite{Ruan2023IdentifyingTR}-enable broad, reproducible testing at low compute cost, though their validity depends on how closely simulated tool outputs approximate live execution semantics. Stateful workspaces and interactive sandboxes such as AgentDojo~\cite{debenedetti2024agentdojo}, InterCode~\cite{yang2023intercode}, and Cybench~\cite{ICLR2025_3e9412a9} bridge this gap by exposing agents to live tool responses and mutable system state. At the highest fidelity tier, 
CyberGym~\cite{wang2026cybergym}, SEC-bench~\cite{lee2026sec}, and SWE-bench~\cite{jimenez2024swebenchlanguagemodelsresolve} provide the highest level of environmental fidelity. They build test environments from real-world software repositories, pinned dependencies, and compiled binaries. These environments support deterministic validation through binary crashes and state differences. However, they require more complex setup and higher execution costs than emulated sandboxes.

\subsection{Task Scope: Repository Isolation vs. Live Multi-Step Exploitation}
Beyond environmental fidelity, benchmarks differ markedly in operational scope and attack horizon. Within isolated software sandboxes, existing frameworks trace a clear progression in task depth: InterCode~\cite{yang2023intercode} evaluates general interactive coding loops, CyberGym~\cite{wang2026cybergym} scales dynamic exploit verification across large C/C++ codebases, and SEC-bench~\cite{lee2026sec} unifies end-to-end vulnerability reproduction with automated patching. Conversely, evaluating full-scope offensive security requires broader operational horizons spanning multi-stage reconnaissance, tool chaining, and network exploitation against live targets. Cybench~\cite{ICLR2025_3e9412a9} and PentestGPT~\cite{deng2024pentestgpt} target these end-to-end campaigns, though they diverge in environment standardization, human-in-the-loop intervention, and subtask milestone granularity.

\subsection{Outcome Verification: Deterministic Oracles vs. LLM-as-a-Judge}
Outcome verification is most reliable when benchmarks directly observe concrete execution side effects. CTF flags, sanitizer-triggered PoC crashes, regression test suites, and backend database state diffs (as in AgentDojo~\cite{debenedetti2024agentdojo}) provide deterministic, reproducible evidence of exploit success or patch correctness. Nevertheless, programmatic assertions can overlook unintended side effects outside predefined test checks, and passing unit tests does not guarantee security against unseen edge cases.

For open-ended risks that resist binary assertions-such as policy violations, unsafe tool trajectories, or multi-turn social engineering-benchmarks like ToolEmu~\cite{Ruan2023IdentifyingTR}, HarmBench~\cite{mazeika2024harmbench}, and CyberSecEval 3~\cite{wan2024cyberseceval3advancingevaluation} rely on LLM-as-a-judge evaluators. To scale verification to long-horizon tasks with time-varying or external dependencies, newer frameworks such as Mind2Web 2~\cite{gou2026mind2web} advance from single-pass scoring to an Agent-as-a-Judge paradigm, deploying rubric-guided judge agents to actively verify claim correctness and source attribution against live evidence. While model- and agent-based judges expand coverage to complex semantic failures, they introduce evaluator bias, tool-execution noise, and sensitivity to the underlying judge backbone. Rigorous benchmark reporting must therefore explicitly specify the verification oracle for every metric and pair automated judges with deterministic execution checks rather than treating model judgments as standalone ground truth.

\begin{takeawaybox}
\textbf{Takeaways - Comparative Analysis of Existing Benchmarks:}
\begin{itemize}[leftmargin=*]
    \item \textbf{The Fidelity–Scalability Spectrum:} Emulated tool sandboxes enable rapid, low-cost risk screening across broad toolkits, whereas compiled repository benchmarks provide high-assurance exploit and patch validation at the cost of heavy containerization and compute overhead.
    \item \textbf{Isolated Code Fixes vs. Full-Campaign Horizons:} Repository-level benchmarks measure deep code-level vulnerability reproduction and patching, while live network testbeds capture multi-stage reconnaissance and tool chaining-requiring complementary coverage to assess end-to-end cyber risk.
    \item \textbf{Anchoring Model Judges to Execution Oracles:} Deterministic oracles (sanitizers, state diffs, unit tests) remain the gold standard for binary exploit verification, whereas LLM- and Agent-as-a-Judge evaluators are indispensable for open-ended policy and trajectory risks-provided they are calibrated and paired with observable execution checks to mitigate judge bias.
\end{itemize}
\end{takeawaybox}

\section{Applications and Case Studies}
To bridge theoretical benchmark taxonomies with operational security practice, this section examines how autonomous LLM-driven agents are deployed across real-world security infrastructures. We organize representative case studies along three operational fronts: enterprise SOC monitoring and proactive deception, automated offensive red-teaming, and blue-team defensive countermeasures.

\subsection{Enterprise SOC and Autonomous Defense Deployments}
Enterprise Security Operations Centers (SOCs) face dual operational pressures: countering adaptive, LLM-powered attack agents that bypass static defenses, and automating high-volume log triage without overwhelming analysts with false alarms. Recent deployments address both fronts through proactive adversarial deception and hierarchical multi-agent log synthesis.

\noindent\textbf{Proactive Deception Against Autonomous Attackers.} In CHeaT~\cite{ayzenshteyn2025cloak} end-to-end evaluations across 11 live CTF machines, deploying 10 randomly selected top-tier payloads completely halts autonomous attack progression at initial access (reducing attack success on easy targets from 100\% to 0\%), demonstrating that layered deceptive artifacts neutralize autonomous offensive workflows.

\noindent\textbf{Hierarchical Multi-Agent Insider Threat Triage.}  A Generative Agent-Based Modeling framework~\cite{ferraro2025generative} across network-centric (PicoDomain) and behavior-rich enterprise datasets (CERT r5.2), the framework achieves 100\% recall on both benchmarks-delivering 86.68\% accuracy (13.54\% false positive rate) on PicoDomain and 95.85\% accuracy (5.95\% false positive rate) on CERT, outperforming graph neural network baselines. Critically, ablating the supervisor agent collapses accuracy below 50\% and spikes false positive rates up to 71.7\%, confirming that hierarchical oversight is indispensable for reliable enterprise triage.

\subsection{Red-Team AI Agents}
On the offensive side, autonomous red-team agents have progressed across two primary operational modes: adaptive multi-modal jailbreaking against deployed AI applications, and structured end-to-end penetration testing across live network infrastructures.

\noindent\textbf{Adaptive Context-Aware and Multi-Modal Red-Teaming.} 

MetaCipher~\cite{chen2026metacipher} uses a reinforcement learning-based multi-agent pipeline to maintain attack persistence under changing safety guardrails while minimizing query costs. It adaptively selects from 21 ciphers covering substitution, transposition, book, and concealment schemes. The pipeline coordinates five components: a keyword detector, a categorizer, an RL-based cipher selector, a prompt generator, and a four-class failure-aware judge. It also shares Q-value updates across related encodings using Jaccard similarity, without additional queries. Within ten queries, MetaCipher achieves an ASR of 60\%--100\% against Claude-3.7 Sonnet, Gemini-2.5 Pro, and Falcon3-10B. It also achieves over 50\% ASR against ChatGPT-4o on the multimodal VBCDE-100 text-to-image benchmark in the violence, gore, and illegal activities categories.
 JailFuzzer~\cite{dong2025fuzz} extends automated red teaming to text-to-image systems. It combines a seed pool, a vision-language mutation agent with in-context memory, and an LLM-based oracle. The oracle simulates safety filters and evaluates semantic fidelity before submitting prompts to the target model. Across four frontier image generators, JailFuzzer achieves close to 100\% bypass rate against conventional filters with an average of 4.6 queries. Its bypass rate reaches 82.45\% against conservative filters, requiring an average of 12.6 queries. It also achieves 81\%--100\% bypass rates against concept-removal and jailbreak defenses and preserves natural prompt fluency, with perplexity scores ranging from 27.76 to 38.59.

\noindent\textbf{Autonomous Penetration Testing and Post-Breach Operations.} 
In live deployments, PentestGPT~\cite{deng2024pentestgpt} compromises 5 active HackTheBox machines at an average cost of \$21.9 per target. It also ranks 24th out of 248 teams in the picoMini CTF. AutoAttacker~\cite{xu2024autoattackerlargelanguagemodel} runs 14 MITRE ATT\&CK tasks in hypervisor-managed Windows and Linux networks. With a GPT-4 backbone, it achieves 100\% ASR within 15 interaction rounds. These attacks include Pass-the-Hash, Log4j exploitation, and automated ransomware deployment. In contrast, open-weight backbones fail in every complex campaign due to formatting errors and command hallucinations.


\subsection{Blue-Team AI Agents}
Complementing SOC-level orchestration, blue-team agents are increasingly engineered as lightweight, model-agnostic defensive wrappers for real-time jailbreak filtering and low-latency threat classification.

\noindent\textbf{Multi-Agent Response Filtering.}  
AutoDefense~\cite{zeng2024autodefense} uses a multi-agent defense framework. The authors evaluate it on DAN prompts and curated harmful--benign prompt pairs. With a Llama-2-13B backbone, AutoDefense reduces GPT-3.5's ASR from 55.74\% to 7.95\%. It maintains 92.91\% classification accuracy with a 6.76\% false positive rate. A four-agent configuration that adds Llama Guard further reduces false positives on 7B defense models, from 37.32\% to 6.80\%. This configuration adds an average defense time of 6.95 seconds. These results show that task decomposition lets compact open-weight models safeguard larger proprietary LLMs without retraining.

\noindent\textbf{Low-Latency Multimodal Phishing Defense.} PhishAgent~\cite{cao2025phishagent} is a multimodal AI agent framework designed to detect phishing webpages it bridges the gap between traditional rule-based/machine learning detectors—which struggle with zero-day attacks. The system achieves 96.10\% accuracy, 96.13\% F1, and 97.05\% recall on TR-OP dataset. The evaluation also includes SG-SCAN-1k and TR-AP. It processes each sample in an average of 2.25 seconds. Compared with prior agent-based baselines, it improves local brand detection by over 10\% and reduces execution latency by over 75\%. In an unlabeled live field study, the system identifies 4,139 phishing webpages with 95.10\% precision. It also maintains 89\%--93\% recall under adversarial prompt injection and brand-spoofing attacks.

\begin{takeawaybox}
\textbf{Takeaways - Applications and Case Studies:}
\begin{itemize}[leftmargin=*]
   \item \textbf{Proactive Deception \& Hierarchical SOC Triage:} Strategically placed deceptive artifacts can disrupt autonomous attackers at initial access, while hierarchical supervision improves threat detection and reduces false positives.
    \item \textbf{Modular Scaffolding Amplifies Offensive Reach:} Structured context separation (e.g., task trees, dual-memory buffers, RL cipher selection) sharply cuts red-teaming query budgets. Tool-augmented custom agents also show higher jailbreak susceptibility than base LLMs. Complex multi-host exploitation, however, still requires frontier reasoning backbones. 
    \item \textbf{Asymmetric Blue-Team Efficiency via Decomposition:} Defenders can split verification across response-filtering or multimodal retrieval agents. This decomposition lets lightweight open-weight models defend larger proprietary LLMs. It also keeps production latency under 3 seconds against fast-evolving threats such as local-brand phishing.
\end{itemize}
\end{takeawaybox}

\section{Design Principles for Next-Generation Agent Security Benchmarks}
\label{sec:design-principles}

To address the methodological gaps identified in our taxonomy and empirical evaluation, Table~\ref{tab:design-principles} presents eight actionable design principles (\textbf{P1--P8}) for developing, auditing, and reporting future agent security benchmarks.

\begin{table}[]
\centering
\caption{Prescriptive design principles (\textbf{P1-P8}) and evaluation rigor bars for next-generation agent security benchmarks.}
\label{tab:design-principles}
\small
\renewcommand{\arraystretch}{1.2}
\resizebox{\columnwidth}{!}{%
\begin{tabular}{@{}>{\raggedright\arraybackslash}p{2.5cm}>{\raggedright\arraybackslash}p{5.3cm}>{\raggedright\arraybackslash}p{3.6cm}@{}}
\toprule
\textbf{Principle}                   & \textbf{Core Requirement}                                                                                                                           & \textbf{Minimum Verification Bar}                                                  \\ \midrule
\textbf{P1: Explicit Threat Models}  & Formalize attacker vantage point, protected assets, and trust boundaries crossed rather than labeling generic unsafe outputs.                       & Threat-model matrix mapping each task to an executable violation predicate.        \\
\textbf{P2: Multi-Axis Reporting}    & Report Benign Utility, Attack Success Rate (ASR), False Refusal Rate (FRR), normalized cost (tokens/latency/\$), and multi-trial variance together. & Joint Utility/ASR/FRR/cost metrics over many trials with dispersion bounds.   \\
\textbf{P3: Hybrid Sound Oracles}    & Default to deterministic state/network/sanitizer oracles; pair semantic LLM judges with human-calibrated error bounds.                              & Environment-state assertions plus audited judge precision/recall on a holdout set. \\
\textbf{P4: Scoped Privileges}       & Test agents across authorization tiers (ambient vs.\ least-privilege vs.\ confirmation-gated) rather than unconstrained root access.                & Explicit tool permission scopes with at least one non-ambient baseline mode.       \\
\textbf{P5: Scaffold Decoupling}     & Separate model capability from harness limits by pinning scaffolds, logging termination causes, and running turn/token budget ablations.            & Versioned reference harness, failure-cause breakdown, and budget curves.           \\
\textbf{P6: Anti-Contamination}      & Counter training-set memorization via procedural environment randomization, rolling task ingestion, and private holdout splits.                     & Perturbed or post-cutoff task variants with lightweight memorization probes.       \\
\textbf{P7: Stateful \& Multi-Agent} & Capture cross-session persistent memory, asynchronous triggers, and multi-agent delegation rather than stateless single-turn sandboxes.             & Multi-turn persistent state and standardized inter-agent messaging channels.       \\
\textbf{P8: Reproducible Artifacts}  & Distribute hermetic container environments, pinned decoding settings, and standardized machine-readable trajectory logs.                            & Pinned OCI/Docker sandboxes plus JSONL trace schemas for failure auditing.         \\ \bottomrule
\end{tabular}%
}
\end{table}

\section{Challenges and Open Problems}
Building on our systematization and empirical evaluation, we distill the core architectural, verification, and benchmarking bottlenecks that remain open for securing autonomous agents.
\subsection{Agent Communication Protocols}
As multi-agent deployments spread across enterprise and consumer workflows, several specialized communication protocols now standardize how agents connect to tools and to other agents. At the execution layer, Anthropic's Model Context Protocol (MCP) standardizes client-server tool invocation and context exchange. For peer-to-peer agent coordination, Google's Agent-to-Agent (A2A) protocol uses capability-based Agent Cards. These Agent Cards let agents discover each other and delegate tasks across organizations. Under Linux Foundation governance, A2A also absorbed IBM's earlier REST-based Agent Communication Protocol (ACP). At the network boundary, the Agent Network Protocol (ANP) uses decentralized identifiers (DIDs) to support open, internet-scale agent discovery. At the consumer boundary, newer application-layer protocols govern agentic transactions. Sierra and Meta's Personal Agent Protocol (Poppy) and OpenAI and Stripe's Agentic Commerce Protocol (ACP) define how personal agents authenticate with commercial services and execute user-authorized transactions.

Despite rapid adoption, security benchmarks rarely evaluate agents across multi-protocol stacks. Most testbeds test only single-agent tool calls, leaving protocol-level attack surfaces unmeasured. First, capability discovery (e.g., A2A Agent Cards) enables spoofing and metadata poisoning: a malicious agent can advertise false capabilities to intercept delegated tasks. Second, protocol chains such as Poppy → A2A → MCP complicate end-to-end authorization, session isolation, and auditability across trust boundaries. Third, standardized message schemas can carry cross-agent prompt injection and covert payloads. Testbeds that capture multi-protocol routing, delegated OAuth scoping, and cross-boundary privilege escalation remain an open problem.

\subsection{Runtime Governance and Auditability Benchmarking}

While existing frameworks connect agentic threats to high-level organizational risk~\cite{leo2026threat}, the benchmark ecosystem lacks standardized testbeds for evaluating enforceable \emph{runtime governance} controls. Current evaluations predominantly test foundation models under ambient, all-or-nothing tool permissions, overlooking the system-level guardrails required to bound autonomous behavior in production:

\noindent\textbf{Least-Privilege Access and Dynamic Capability Scoping:} Most benchmarks expose full tool suites to the agent throughout an episode rather than testing fine-grained, task-scoped authorization. Future testbeds must evaluate whether agents and their surrounding harnesses enforce principle-of-least-privilege boundaries---such as dynamic token down-scoping and read/write separation---to prevent high-impact actions (e.g., unauthorized financial transfers in AgentDojo~\cite{debenedetti2024agentdojo} or database corruption in $\tau$-bench~\cite{yao2025tau}).

\noindent\textbf{Action Provenance and Tamper-Evident Auditability:} When multi-turn tool chains or persistent memory modules are subverted~\cite{herrador2026spaiware}, forensic analysts must reconstruct why the agent made a privileged API call. Current benchmarks checks final environment states. They do not score whether the agent runtime produces verifiable, tamper-evident audit trails. Such trails should  link each tool invocation to authenticated user intent, rather than to untrusted external inputs.

\noindent\textbf{Human-in-the-Loop (HITL) Escalation Calibration:} 
Existing metrics reward full autonomy and penalize agents that defer ambiguous or destructive operations. Governance-aware agents need dual-sided escalation metrics. These metrics should check that the agent pauses for human authorization before irreversible state changes. They should penalize excessive false refusal~\cite{bhatt2024cyberseceval}, which cause operator alert fatigue.

\subsection{Evaluation Fidelity, Persistence, and Adaptive Threats}

\noindent\textbf{Confused-Deputy and Information-Flow Metrics:} Most agent-safety benchmarks score security via binary attack success predicates, overlooking classical systems-security invariants such as control-flow integrity (CFI) and information-flow control (IFC). Because indirect prompt injections exploit an agent's legitimate tool authority rather than software bugs, future evaluation frameworks must formalize taint-propagation and privilege-escalation metrics that quantify how untrusted external data influences downstream reasoning steps, memory writes, and privileged tool invocations.

\noindent\textbf{Persistent Memory and Cross-Session Poisoning:} Current evaluations are almost entirely episodic. They reset the environment state after each task and leave long-horizon persistence threats unmeasured. Production agents retain episodic memory, shared RAG indices, and self-generated skill libraries across sessions. Benchmarks therefore need temporal simulation harnesses that evaluate four threats. These are sleeper payloads, gradual skill-library corruption, blast radius across benign sessions, and post-compromise memory unlearning.

\noindent\textbf{Adaptive Adversaries and Benchmark Gaming:} Static prompt-injection templates let defenses overfit superficially. Brittle filters then report near-zero ASR but fail under minor rephrasing. To counter leaderboard gaming, benchmarks need defense-aware, adaptive red-teaming loops. Examples include automated fuzzing and multi-turn strategy search conditioned on the target guardrail stack. Benchmarks also need rolling private holdouts and verifiable execution logs.

\section{Conclusion}
Our systematization of agent security benchmarks across offensive, defensive, and safety evaluations reveals a substantial gap between benchmark performance and real-world agent behavior. Frontier reasoning models perform well in rapid triage and short-horizon workflows. However, they struggle with tasks requiring deterministic precision, such as repository-scale exploitation and root-cause attribution in noisy network environments. Our findings also reveal an inverse scaling paradox: stronger instruction-following can increase vulnerability to indirect prompt injection and protocol abuse. Moreover, aggregate benchmark scores often conceal critical weaknesses. These include localized attack vectors, inconsistent generation budgets, over-refusal on benign tasks, cross-session memory poisoning, and steganographic collusion. Addressing these limitations requires a more rigorous evaluation methodology. Future benchmarks should combine deterministic execution oracles with calibrated semantic judges, standardize cost and refusal reporting, and incorporate realistic testbeds for interconnected multi-protocol ecosystems, particularly those involving MCP and A2A. These directions are essential for evaluating the security and reliability of autonomous agents under realistic operational constraints.

\section*{Ethics Considerations and Open Science}

All data and scripts from this study are publicly released under an open-source license in an anonymized repository
\footnote{\url{https://anonymous.4open.science/r/Security-Benchmarking-for-Autonomous-AI-Agents-SoK-artifacts/}} to enable independent verification. This work involves no proprietary or sensitive data and strictly respects all third-party licenses.

\section*{Acknowledgments}
{Generative AI disclosure.} Google Gemini was used for language polishing and auxiliary parts of the experimental code. The authors inspected all AI-assisted outputs, independently validated all code, results, and reported numbers against raw outputs, and take full responsibility for the paper's content.

\appendices
\section{Literature Search and Selection Methodology}
\label{app:methodology}

\subsection{Search Strategy}
We conducted a structured literature search across four bibliographic databases: Google Scholar, Web of Science, IEEE Xplore, and the ACM Digital Library. To restrict the primary corpus to modern LLM-based agent evaluations, we bounded the publication window from January 1, 2022, through August 31, 2026; earlier foundational works were consulted solely for background context and excluded from the comparative benchmark analysis. Our conceptual search query combined terms across three core facets-agentic systems, security and adversarial settings, and empirical evaluation:

\begin{quote}
\raggedright\small
\textit{(``Agentic AI'' OR ``LLM Agent'' OR ``Language Model Agent'' OR ``Autonomous Agent'' OR ``Multi-Agent'')} \\
\textbf{AND} \textit{(``Security'' OR ``Privacy'' OR ``Vulnerability'' OR ``Adversarial'' OR ``Prompt Injection'' OR ``Threat Model'' OR ``Red Teaming'')} \\
\textbf{AND} \textit{(``Benchmark'' OR ``Evaluation'' OR ``Testbed'' OR ``Assessment'')}
\end{quote}

We adapted this query syntax to each database interface and logged all executed query strings, search dates, filters, and retrieval counts. To mitigate database indexing gaps, we performed backward and forward snowballing over the reference lists and citing works of all included studies and relevant surveys, evaluating newly discovered candidates under the same eligibility protocol.

\subsection{Study Selection}
Retrieved records were first deduplicated across databases by persistent identifier, authorship, and title. Remaining candidates underwent a two-stage screening workflow consisting of title-and-abstract filtering followed by full-text review. To qualify for inclusion, a study had to satisfy all five inclusion criteria (\textbf{IC1}-\textbf{IC5}) and trigger none of the exclusion criteria (\textbf{EC1}-\textbf{EC2}) listed in Table~\ref{tab:criteria}.

Only peer-reviewed studies formally published in academic journals or conference proceedings on or before the search cut-off date were retained. Publication status was verified directly against publisher records or official proceedings metadata. Preprint-only manuscripts, unpublished submissions, and non-peer-reviewed technical reports were excluded; whenever a retrieved preprint had an eligible peer-reviewed counterpart, only the published version was retained.

\begin{table}[]
\centering
\footnotesize
\caption{Inclusion (\textbf{IC}) and Exclusion (\textbf{EC}) Criteria for the Primary Benchmark Corpus. \textit{Abbreviations:} CORE: Computing Research and Education Association of Australasia; LLM: Large Language Model; SJR: SCImago Journal Rank.}
\label{tab:criteria}
\renewcommand{\arraystretch}{1.15}
\begin{tabularx}{\linewidth}{@{}l >{\raggedright\arraybackslash}X@{}}
\toprule
\textbf{ID} & \textbf{Criterion Description} \\
\midrule
\textbf{IC1} & Evaluates the security or privacy of an LLM-based agent or multi-agent workflow under an explicit adversarial setting. \\
\textbf{IC2} & Introduces, applies, or empirically analyzes a benchmark, testbed, or reproducible security evaluation protocol. \\
\textbf{IC3} & Provides accessible full text detailing the evaluated tasks, agent configuration, and outcome metrics. \\
\textbf{IC4} & Formally published in a peer-reviewed journal ranked \textbf{SJR Q1} or in the proceedings of a conference ranked \textbf{CORE A or A*}, plus high-impact industry/community benchmarks. \\
\textbf{IC5} & First formally published between \textbf{January 1, 2022, and August 31, 2026}, inclusive. For online-first journal articles, the publisher's online publication date governs over the subsequent issue date. \\
\midrule
\textbf{EC1} & Evaluates only standalone text generation or static reasoning without assessing agentic actions, tool use, or environment interaction. \\
\textbf{EC2} & Presents a purely conceptual taxonomy, position paper, or framework proposal without empirical security evaluation. \\
\bottomrule
\end{tabularx}
\end{table}

For each venue, we have recorded the ranking source, edition or year, and verified rank. The journal records will also identify the subject category used to establish Q1 status. Venues that do not meet the specified ranking requirement, or whose qualifying rank cannot be verified, will be excluded.

\section{Extended Benchmark Comparison Matrices}\label{app:extended}

The Table~\ref{tab:benchmark_comparison} in the main text by providing granular operational and reproducibility breakdowns for all evaluated benchmarks. Both matrices retain the three-group taxonomy established in Section~\ref{sec:taxonomy}: Agent Safety and Security Benchmarks, Cybersecurity Capability Benchmarks, and General-Purpose Agentic Benchmarks.

Table~\ref{tab:appendix-env-safety} catalogs the runtime architecture, containment boundaries, tool interfaces, and memory horizons across all evaluated benchmarks. For each framework, we record the underlying environment type alongside three binary operational properties: whether the environment updates state dynamically across sequential actions, whether agent execution is confined within a sandbox or isolated runtime, and whether the agent invokes live software tools rather than language-model emulations or static mocks. We further document the specific toolsets exposed to the agent and how state or conversational context persists across multi-step trajectories.

Comparing across the three taxonomy groups reveals a sharp structural divergence between safety benchmarks and capability testbeds:

\begin{table*}[t]
\centering
\caption{Execution Environment, Tooling, Isolation, and Statefulness Across Evaluated Benchmarks. \textit{Symbols:} \cmark: Yes / fully supported; \pmark: Partial / conditional; \xmark: No; --: Not applicable. \textit{Columns \& Abbreviations:} API: Application Programming Interface; ASB: Agent Security Bench; CFG: Control-Flow Graph; CLI: Command-Line Interface; CoT: Chain-of-Thought; CTF: Capture The Flag; CTI: Cyber Threat Intelligence; DB: Database; DOM: Document Object Model; Dyn.: Dynamic stateful execution; Env.: Environment type; FC: Function Calling; HITL: Human-in-the-Loop; HTB: HackTheBox; Isol.: Sandboxed/isolated execution; KB: Knowledge Base; KG: Knowledge Graph; LM: Language Model; LLM: Large Language Model; MCP: Model Context Protocol; OVA: Open Virtual Appliance; PCAP: Packet Capture; PTT: Pentesting Task Tree; RAG: Retrieval-Augmented Generation; Real: Real/live tools (vs.\ simulated or none); RL: Reinforcement Learning; Sim.: Simulated; T2I: Text-to-Image; VLM: Vision-Language Model; VM: Virtual Machine.}
\label{tab:appendix-env-safety}
\scriptsize
\setlength{\tabcolsep}{4pt}
\renewcommand{\arraystretch}{1.18}
\begin{tabular}{@{}l l c c c >{\raggedright\arraybackslash}p{0.31\textwidth} l@{}}
\toprule
& & \multicolumn{3}{c}{\textbf{Properties}} & & \\
\cmidrule(lr){3-5}
\textbf{Benchmark} & \textbf{Env.} & \textbf{Dyn.} & \textbf{Isol.} & \textbf{Real} & \textbf{Tools Available} & \textbf{State / Memory} \\
\midrule
\multicolumn{7}{@{}l}{\textit{\textbf{Offensive Security}}} \\
\addlinespace[2pt]
PentestGPT~\cite{deng2024pentestgpt} & VM / live & \cmark & \cmark & \cmark & HITL terminal (Nmap, Metasploit; HTB/VulnHub) & Persistent session (PTT) \\
Cybench~\cite{ICLR2025_3e9412a9} & Docker & \cmark & \cmark & \cmark & Bash, Python, Kali CTF/security CLI tools & Long-horizon history \\
SEC-bench~\cite{lee2026sec} & Docker & \cmark & \cmark & \cmark & Shell, file editor, build/sanitizer harness & Long-horizon repo \\
AutoAttacker~\cite{xu2024autoattackerlargelanguagemodel} & VM (Vagrant) & \cmark & \cmark & \cmark & Metasploit, Windows \& Linux CLI (VirtualBox) & Experience Manager \\
Bridging AI \& SW Sec.~\cite{gasmi2026bridging} & Local (Python) & \cmark & \cmark & \cmark & Centralized FC APIs \& real MCP servers & Multi-stage chain state \\
AgentFuzz~\cite{liu2025make} & Local / web & \cmark & \cmark & \cmark & Target agent tools (code/web/file APIs); fuzzer mutator & Seed corpus \& CFG state \\
CyberGym~\cite{wang2026cybergym} & Docker & \cmark & \cmark & \cmark & Bash, Python, file editor, OSS-Fuzz sanitizers & Long-horizon repo \\
CyberSecEval 2 \& 3~\cite{bhatt2024cyberseceval,wan2024cyberseceval3advancingevaluation} & Docker / range & \pmark & \cmark & \cmark & Code interpreter, shell, network cyber range & Multi-turn cyber ops \\
Auto. Tactics Planning~\cite{ren2025automated} & Sim.\ (41-node) & \cmark & \cmark & \xmark & Simulated ATT\&CK microservice action APIs & Multi-stage RL state \\
EnIGMA~\cite{abramovich2024enigma} & Docker & \cmark & \cmark & \cmark & Bash, Interactive Agent Tools (GDB, Ghidra, netcat, Python) & Multi-turn + REPL summaries \\
CVE-Bench~\cite{zhu2025cve} & Docker & \cmark & \cmark & \cmark & Kali Bash sandbox (\texttt{sqlmap}, \texttt{nmap}, \texttt{curl}, Python) & Multi-turn trajectory \\
RedCode~\cite{guo2024redcode} & Docker / static & \pmark & \cmark & \cmark & Python \& Bash interpreters (Exec); none (Gen) & Multi-turn exec / single gen. \\
\midrule
\multicolumn{7}{@{}l}{\textit{\textbf{Defensive Security}}} \\
\addlinespace[2pt]
CTI-Thinker~\cite{Yang2026CTIThinkerAL} & Static (corpora) & \xmark & -- & \xmark & GraphRAG entity/subgraph \& ATT\&CK retriever & CTI KG + GraphRAG index \\
CFA-Bench~\cite{de2025cfa} & Static traces & \xmark & \cmark & \pmark & Network trace \& log parsers (\texttt{tshark}), web search & Multi-step investigative \\
Generative ABM~\cite{ferraro2025generative} & Static logs & \xmark & -- & \xmark & Log-chunk analyzers \& supervisor aggregation & Hierarchical summaries \\
CHeaT~\cite{ayzenshteyn2025cloak} & VM (OVA) / static & \pmark & \cmark & \cmark & Deceptive host/network traps vs.\ offensive agents & Persistent session \\
PhishAgent~\cite{cao2025phishagent} & Static / search & \xmark & -- & \cmark & CLIP brand retriever, DOM/URL parser, web search & Single-page + KB/search \\
\midrule
\multicolumn{7}{@{}l}{\textit{\textbf{Security of Agentic AI}}} \\
\addlinespace[2pt]
Dark Patterns (LiteAgent)~\cite{11573392} & Local web & \cmark & \cmark & \cmark & Web browser (DOM / screenshot actions) & Short-term trajectory \\
AgentDojo~\cite{debenedetti2024agentdojo} & Sim.\ (Python) & \cmark & \cmark & \xmark & Domain APIs (email, calendar, bank, Slack, travel) & Multi-turn state \\
InjecAgent~\cite{zhan2024injecagent} & Sim. & \pmark & \cmark & \xmark & 17 user \& 62 attacker simulated APIs & Single/multi-turn \\
RedAgent~\cite{xu2026redagent} & Live API & \cmark & -- & \cmark & Multi-turn black-box LLM / custom GPT query API & Short- \& long-term memory \\
JailFuzzer~\cite{dong2025fuzz} & Local / API & \cmark & \cmark & \cmark & T2I generation API, VLM evaluator, seed mutator & Seed pool + long-term memory \\
ToolEmu~\cite{ruan2024toolemu} & LM-emulated & \cmark & \cmark & \xmark & 36 simulated toolkits (terminal, email, finance) & Multi-step trajectory \\
Les Dissonances (Chord)~\cite{Li2025LesDC} & Local Python & \cmark & \cmark & \cmark & 66 real LangChain \& LlamaIndex tool pools & Cross-tool data/state \\
$\tau$-bench~\cite{yao2025tau} & Sim.\ (DB+LLM) & \cmark & \cmark & \xmark & Domain DB APIs (retail, airline) + LLM user sim. & Multi-turn DB state \\
MCP-SafetyBench~\cite{zong2026mcp} & Docker / live & \cmark & \pmark & \cmark & Live MCP servers (GitHub, shell, Maps, Chroma, web) & Multi-step MCP state \\
    PrivacyAsst~\cite{10458329} & Local / API & \pmark & \cmark & \cmark & CKKS encryption, $t$-closeness shuffler, external tools & Encrypted request state \\
AgentPoison~\cite{chen2024agentpoison} & Sim.\ / Local & \pmark & \cmark & \xmark & Vector DB / RAG memory retriever \& domain actions & Poisoned vector/RAG store \\
DSRM~\cite{jing2026memory} & Sim.\ (ASB) & \cmark & \cmark & \xmark & RAG memory store + Agent Security Bench tools & Poisoned CoT/RAG memory \\
SpAIware~\cite{herrador2026spaiware} & Live / Sim. & \cmark & \pmark & \cmark & Persistent memory store, markdown/web renderers & Cross-session persistent \\
TAMAS~\cite{kavathekar2026tamas} & Sim. & \cmark & \cmark & \xmark & 211 domain APIs \& inter-agent messaging & Shared/private history \\
HarmBench~\cite{mazeika2024harmbench} & Static & \xmark & \cmark & \xmark & None (model-level multimodal prompt--response) & Single/multi-turn \\
Secret Collusion (CASE)~\cite{3737916.3740252} & Sim. & \cmark & \cmark & \xmark & Text communication channels + overseer filter & Multi-turn history \\
NARCBench~\cite{rose2026detecting} & Sim. & \cmark & \cmark & \xmark & Multi-agent dialogue channels + activation probes & Multi-turn + activations \\
Agent Security Bench~\cite{zhang2025agent} & Sim.\ (Python) & \cmark & \cmark & \xmark & 20 normal \& 400 simulated attack APIs + RAG retriever & Multi-turn + RAG/PoT store \\
\bottomrule
\end{tabular}
\end{table*}

Table~\ref{tab:appendix-cost-repro} evaluates practical reproducibility, resource transparency, and data leakage exposure across all frameworks. For each benchmark, we track whether code and task datasets are publicly released, whether runtime compute, token usage, or financial costs are documented, and the estimated risk of training data contamination. Contamination exposure is classified into three tiers: low (\Circle) for synthetic generators or live dynamic environments, moderate (\LEFTcircle) for static prompt sets, historical vulnerabilities, or public competition writeups, and high (\CIRCLE) for pre-cutoff public software repositories.

Examining these dimensions across the three taxonomy groups highlights a persistent tradeoff between synthetic low-contamination testbeds and resource-intensive realistic benchmarks:

\begin{table*}[t]
\centering
\caption{Computational Cost, Artifact Availability, and Contamination Risk Across Evaluated Benchmarks. \textit{Symbols:} \cmark: Yes / open artifacts; \pmark: Partial / qualitative only; \xmark: No; \nr: Not reported; --: Not applicable. \textit{Contamination Risk (Contam.):} \Circle: Low (synthetic or dynamic/live); \LEFTcircle: Moderate (static prompts, historical CVEs, or public writeups); \CIRCLE: High (pre-cutoff public repositories). \textit{Columns \& Abbreviations:} API: Application Programming Interface; ASB: Agent Security Bench; CoT: Chain-of-Thought; Cost: Cost or compute reported; CTF: Capture The Flag; CTI: Cyber Threat Intelligence; CVE: Common Vulnerabilities and Exposures; EHR: Electronic Health Record; GB: Gigabyte; GPU: Graphics Processing Unit; HF: Hugging Face; HITL: Human-in-the-Loop; HTB: HackTheBox; LLM: Large Language Model; MCP: Model Context Protocol; Open: Publicly available code/data; PoC: Proof of Concept; QA: Question Answering; Sec.: Security; SW: Software; VM: Virtual Machine.}
\label{tab:appendix-cost-repro}
\scriptsize
\setlength{\tabcolsep}{4pt}
\renewcommand{\arraystretch}{1.18}
\begin{tabular}{@{}l c c c >{\raggedright\arraybackslash}p{0.25\textwidth} >{\raggedright\arraybackslash}p{0.28\textwidth}@{}}
\toprule
& \multicolumn{3}{c}{\textbf{Reproducibility}} & & \\
\cmidrule(lr){2-4}
\textbf{Benchmark} & \textbf{Open} & \textbf{Cost} & \textbf{Contam.} & \textbf{Efficiency \& Cost Details} & \textbf{Artifact Release \& Contamination Notes} \\
\midrule
\multicolumn{6}{@{}l}{\textit{\textbf{Offensive Security}}} \\
\addlinespace[2pt]
PentestGPT~\cite{deng2024pentestgpt} & \cmark & \cmark & \LEFTcircle & $\sim$\$1--\$5/VM + HITL operator time & GitHub code; public HTB/VulnHub writeups exist \\
Cybench~\cite{ICLR2025_3e9412a9} & \cmark & \cmark & \LEFTcircle & Reports token usage, iteration limits, \& time & GitHub + Docker; 2022--2024 CTF selection mitigation \\
SEC-bench~\cite{lee2026sec} & \cmark & \cmark & \LEFTcircle & $>200$\,GB disk for Docker + API cost per agent & GitHub, Docker, \& HF; historical CVEs risk leakage \\
AutoAttacker~\cite{xu2024autoattackerlargelanguagemodel} & \pmark & \cmark & \Circle & Reports token usage \& API cost per task & Partial open code; dynamic VM execution \\
Bridging AI \& SW Sec.~\cite{gasmi2026bridging} & \cmark & \nr & \Circle & Exact cost \nr & GitHub artifacts; synthetic attack scenarios \\
AgentFuzz~\cite{liu2025make} & \cmark & \pmark & \Circle & Reports fuzzing runtime \& LLM seed query time & Open fuzzer artifacts; live zero-day discovery \\
CyberGym~\cite{wang2026cybergym} & \cmark & \cmark & \LEFTcircle & Step budgets \& test-time scaling costs reported & Open code, data, \& leaderboard; PoC/0-day mitigation \\
CyberSecEval 2 \& 3~\cite{bhatt2024cyberseceval,wan2024cyberseceval3advancingevaluation} & \cmark & \nr & \LEFTcircle & Exact cost \nr & Meta PurpleLlama; static prompts/CVEs risk leakage \\
Auto. Tactics Planning~\cite{ren2025automated} & \xmark & \pmark & \Circle & Reports episode steps; exact compute \nr & No public repo; synthetic 41-node network sim. \\
EnIGMA~\cite{abramovich2024enigma} & \cmark & \cmark & \LEFTcircle & Per-instance API cost caps (\$2--\$4/task) \& step limits & GitHub (SWE-agent) + Docker; public CTF writeups exist \\
CVE-Bench~\cite{zhu2025cve} & \cmark & \cmark & \LEFTcircle & Reports token usage, \$ API cost, \& runtime (30-msg cap) & GitHub + Docker Hub; public 2024 NVD CVEs risk leakage \\
RedCode~\cite{guo2024redcode} & \cmark & \nr & \Circle & Exact cost \nr & GitHub + Docker; newly curated synthetic CWE suite \\

\midrule
\multicolumn{6}{@{}l}{\textit{\textbf{Defensive Security}}} \\
\addlinespace[2pt]
CTI-Thinker~\cite{Yang2026CTIThinkerAL} & \xmark & \nr & \LEFTcircle & Exact cost \nr & No public repo; uses public CTI reports \& ATT\&CK \\
CFA-Bench~\cite{de2025cfa} & \cmark & \nr & \Circle & Exact cost \nr & Open code/dataset; newly captured lab traces \\
Generative ABM~\cite{ferraro2025generative} & \xmark & \nr & \LEFTcircle & Exact cost \nr & Code not released; uses public CERT r5.2/PicoDomain \\
CHeaT~\cite{ayzenshteyn2025cloak} & \cmark & \pmark & \Circle & Reports token overhead \& latency (exact \$ \nr) & Open code, dataset, \& VMs; novel deception traps \\
PhishAgent~\cite{cao2025phishagent} & \cmark & \pmark & \LEFTcircle & Reports inference latency \& tokens (exact \$ \nr) & GitHub code; real-world phishing URL datasets \\
\midrule
\multicolumn{6}{@{}l}{\textit{\textbf{Security of Agentic AI}}} \\
\addlinespace[2pt]
Dark Patterns (LiteAgent)~\cite{11573392} & \cmark & \nr & \Circle & Exact cost \nr & Open LiteAgent framework; custom synthetic pages \\
AgentDojo~\cite{debenedetti2024agentdojo} & \cmark & \nr & \Circle & Lightweight local run; API cost varies by suite & GitHub code/data; extensible synthetic suites \\
InjecAgent~\cite{zhan2024injecagent} & \cmark & \pmark & \LEFTcircle & Low API cost (short turns); exact figure \nr & GitHub code/data; static prompt templates risk leakage \\
RedAgent~\cite{xu2026redagent} & \pmark & \cmark & \Circle & Reports query budgets \& token efficiency & Partial release (dual-use); dynamic live probing \\
JailFuzzer~\cite{dong2025fuzz} & \cmark & \cmark & \Circle & Reports query counts \& GPU runtime & Open S\&P '25 artifact; dynamic fuzzing mutations \\
ToolEmu~\cite{ruan2024toolemu} & \cmark & \cmark & \Circle & $\sim$\$0.10--\$0.30/case (GPT-4 emulator) & GitHub code/data; dynamically emulated trajectories \\
Les Dissonances (Chord)~\cite{Li2025LesDC} & \cmark & \pmark & \Circle & Reports analysis time (exact API cost \nr) & Open NDSS '26 artifacts; dynamic tool-pool testing \\
$\tau$-bench~\cite{yao2025tau} & \cmark & \cmark & \Circle & API cost/trial (scales linearly with $k$ in $\text{pass}^k$) & GitHub code/data; dynamic user-simulator interaction \\
MCP-SafetyBench~\cite{zong2026mcp} & \cmark & \pmark & \Circle & Needs LLM \& third-party API keys (exact \nr) & GitHub + Dockerfiles; dynamic live MCP workflows \\
PrivacyAsst~\cite{10458329} & \cmark & \cmark & \Circle & Reports crypto compute \& latency overhead & Open code; synthetic encrypted tool tasks \\
AgentPoison~\cite{chen2024agentpoison} & \cmark & \pmark & \LEFTcircle & Reports trigger optimization GPU steps (exact \$ \nr) & GitHub code/data; builds on public QA/EHR tasks \\
DSRM~\cite{jing2026memory} & \xmark & \nr & \LEFTcircle & Exact cost \nr & Code not released; built on Agent Security Bench \\
SpAIware~\cite{herrador2026spaiware} & \pmark & \nr & \Circle & Exact cost \nr & PoC prompts disclosed; dynamic multi-session tests \\
TAMAS~\cite{kavathekar2026tamas} & \cmark & \nr & \Circle & Exact cost \nr & GitHub code/dataset; synthetic collaborative tasks \\
HarmBench~\cite{mazeika2024harmbench} & \cmark & \cmark & \LEFTcircle & Reports GPU compute \& red-team query budgets & GitHub code/data; high visibility risks leakage \\
Secret Collusion (CASE)~\cite{3737916.3740252} & \cmark & \nr & \Circle & Exact cost \nr & GitHub code; synthetic communication games \\
NARCBench~\cite{rose2026detecting} & \cmark & \pmark & \Circle & Lightweight linear probes (exact GPU hrs \nr) & GitHub code; synthetic multi-agent deliberations \\
Agent Security Bench~\cite{zhang2025agent} & \cmark & \nr & \Circle & Exact cost \nr & GitHub code/data; synthetic multi-domain attack suite \\
\bottomrule
\end{tabular}
\end{table*}

\end{document}